\RequirePackage[T1]{fontenc}

\documentclass[10pt,journal,compsoc]{IEEEtran}
\usepackage{ifpdf}

\usepackage{graphicx}
\usepackage{multirow}
\usepackage[cmex10]{amsmath}
\usepackage{amssymb,bm}
\usepackage{mathtools}
\usepackage{array}
\usepackage{cite}
\usepackage{algorithm}
\usepackage{algorithmicx}
\usepackage[noend]{algpseudocode}
\usepackage[caption=false,font=normalsize,labelfont=sf,textfont=sf]{subfig}
\usepackage{xcolor}
\usepackage{amsthm}
\usepackage{amsfonts}
\usepackage[hidelinks]{hyperref}

\algnewcommand{\Initialize}[1]{%
  \State \textbf{Initialize:}
  \Statex \hspace*{\algorithmicindent}\parbox[t]{.8\linewidth}{\raggedright #1}
}

\hypersetup{%
  pdftitle={Profit-Aware Agent Selection and Verification for Networked Agentic AI Services},
  pdfauthor={Duong The Do, Arash Baharvandi, and Duong Tung Nguyen}
}

\usepackage{enumitem}

\begin{document}

\title{Profit-Aware Agent Selection and Verification for Networked Agentic AI Services}

\author{Duong~The~Do,~\IEEEmembership{Student Member,~IEEE}, Arash~Baharvandi,~\IEEEmembership{Student Member,~IEEE},\\ and~Duong~Tung~Nguyen,~\IEEEmembership{Senior Member,~IEEE}
        % <-this % stops a space
\thanks{The authors are with the School of Electrical, Computer and Energy Engineering, 
Arizona State University, Tempe, AZ, United States. Email: \textit{\{dtdo4,~abaharv1,~duongnt\}@asu.edu.} }
}

\IEEEtitleabstractindextext{
\begin{abstract}
Agentic AI workflows can achieve required output quality
through stronger primary agents or lower-cost agents augmented
with verification. However, verification introduces additional
costs, resource demands, and execution dependencies, making
locally economical capability choices potentially suboptimal
at the system level. We formulate a mixed-integer linear
program that maximizes provider profit by jointly optimizing
workflow admission, primary-agent selection, optional
verification, placement, and scheduling over heterogeneous
cloud infrastructure under workflow-level quality and deadline
requirements, shared-resource capacities, and communication
delays. We establish NP-hardness and show that optimal
verification usage is nonincreasing with uniform positive
verifier-model charges but can respond nonmonotonically to
quality requirements, even without resource contention or
admission changes. We derive sufficient conditions under
which capability allocation and scheduling can be decoupled
without profit loss and prove that decoupling can otherwise
incur arbitrarily large additive losses despite exact
optimization of both stages. We develop a profit- and
QoS-aware greedy scheduler (PQGS) integrating capability
selection, joint primary--verifier placement, bounded
configuration search, and deadline repair, together with a
randomized multi-policy restart extension (PQGS-R) that
guarantees profit no lower than Basic PQGS. Simulations using
trace-derived workflows and controlled agent profiles show
that joint optimization improves provider profit by 2.83\%,
26.43\%, and 20.53\% over verification-free,
mandatory-verification, and premium-only policies,
respectively, and remains profitable under tight deadlines
where decoupled optimization admits no workflows. Both
schedulers handle up to 50 workflows and 535 tasks, with
PQGS-R improving profit by up to 17.47\% over Basic PQGS
and requiring at most 4.23~s across the evaluated instances.
\end{abstract}


 }

\maketitle
\IEEEdisplaynontitleabstractindextext

% BEGIN MAIN LAYOUT SETTINGS
\begingroup
\setlength{\textfloatsep}{10pt plus 2pt minus 2pt}
\setlength{\floatsep}{8pt plus 2pt minus 2pt}
\setlength{\intextsep}{8pt plus 2pt minus 2pt}
\allowdisplaybreaks[4]
\setlength{\abovedisplayskip}{3.5pt plus 1pt minus 1pt}
\setlength{\belowdisplayskip}{3.5pt plus 1pt minus 1pt}
\setlength{\abovedisplayshortskip}{0pt plus 1pt}
\setlength{\belowdisplayshortskip}{3.5pt plus 1pt minus 1pt}
\setlength{\jot}{0.5pt}
% END MAIN LAYOUT SETTINGS

\section{Introduction}
\label{Sec:Intro}

\IEEEPARstart{L}{arge} language models (LLMs) are increasingly
deployed as agents executing multi-stage workflows involving
planning, reasoning, retrieval, tool invocation, and
synthesis~\cite{LiEtAl2026AgencyBench,ZhangEtAl2025AFlow,AgentScope2024}.
Unlike isolated inference requests, agentic AI workflows
comprise interdependent tasks that may require heterogeneous
model capabilities, shared external services, and distributed
computing resources. Serving concurrent workflows %therefore
requires managing tradeoffs among output quality, execution
cost, latency, and resource consumption.

A distinctive feature of agentic AI services is that required
output quality can be achieved through stronger primary agents
or lower-cost agents augmented with verification and, when
supported, output correction. %Recent
Advances in model routing,
cascading, and inference-time computation demonstrate the
potential of exploiting heterogeneous capabilities to improve
the quality--cost tradeoff~\cite{ChenEtAl2023FrugalGPT,AggarwalEtAl2024AutoMix,UnifiedRoutingCascading2024,SnellEtAl2025TestTimeCompute}.
However, verification introduces additional computation, costs,
execution dependencies, and potentially inter-node communication.
Its effectiveness varies across tasks and primary--verifier
pairs, and additional computation does not necessarily improve
output quality~\cite{HuangEtAl2024SelfCorrection,LuEtAl2026Verification,VenkataramaniEtAl2026MASProVe}.

Under the considered service contracts, providers earn revenue
by satisfying workflow-level quality and deadline requirements.
Although a lower-cost primary agent followed by verification
may satisfy the required quality at a lower direct cost,
the additional execution stage may delay downstream tasks
or consume resources needed by other revenue-generating
workflows. Stronger primary execution may therefore be more
profitable at the system level. Unlike conventional workflow
scheduling with a fixed execution graph, primary-agent selection
and optional verification determine both delivered quality
and the effective execution structure. Consequently, the
least-cost capability configuration need not maximize provider
profit, motivating joint capability allocation and scheduling.

Existing research addresses economic cloud resource
management~\cite{JenningsStadler2015CloudResourceManagement,NguyenEtAl2018EdgeMarket,NguyenEtAl2019FogMarket,NguyenEtAl2025EdgePricing},
LLM serving and heterogeneous resource
allocation~\cite{SunEtAl2024Llumnix,JiangEtAl2025HeterogeneousGPU,2026arXiv260407472C},
and agentic workflow configuration and
execution~\cite{ZhugeEtAl2024GPTSwarm,YueEtAl2025MasRouter,PagonasEtAl2025Cortex,DevarajEtAl2026DARCS}.
However, it remains
unclear when verification is economically preferable to
stronger primary execution and when capability decisions
can be made independently of infrastructure scheduling
without sacrificing provider profit. In this paper, we study
profit-aware agent selection and verification for networked
agentic AI services. We treat primary and verifier
capabilities as profiled service options and focus on when
and how they should be selected and scheduled, rather than
on designing the underlying verification mechanisms.
Our main contributions are as follows:

\begin{itemize}[leftmargin=1.5em, itemsep=0pt, topsep=2pt, parsep=0pt, partopsep=0pt]
    \item \textbf{Verification-aware service provisioning:}
    We model verification as an optional execution stage whose selection changes delivered quality, resource consumption, and the availability time and location of usable task outputs.
 We formulate a mixed-integer linear program jointly optimizing workflow admission,
    primary-agent selection, verification, placement, and
    scheduling to maximize provider profit under workflow-level
    quality and deadline requirements, task precedence,
    shared compute and tool capacities, and communication delays.

  \item \textbf{Structural analysis:}
We characterize contrasting economic responses to
verification charges and service-quality requirements.
Increasing uniform positive verifier-model charges induces
nonincreasing optimal verification usage, with expenditure
stability, profit-sensitivity bounds, and a finite
verification-elimination threshold. In contrast, tightening
quality requirements can induce nonmonotonic verification
usage even without admission changes or resource contention.
We further establish sufficient conditions under which
capability allocation and scheduling can be decoupled
without profit loss and prove that decoupling can otherwise
incur arbitrarily large additive losses despite exact
optimization of both stages.

    \item \textbf{Scalable scheduling:}
    We develop a profit- and QoS-aware greedy scheduler (PQGS)
    integrating quality-aware capability selection, resource-aware
    workflow prioritization, joint primary--verifier placement,
    bounded configuration search, and deadline repair.
    Its randomized multi-policy restart extension (PQGS-R)
    diversifies workflow ordering and placement priorities.
    We establish safe screening, quality attainment, feasibility,
    finite termination, and restart dominance, and characterize
    the complexity of the principal computational operations.

    \item \textbf{Economic and operational insights:}
    Simulations using trace-derived workflows and controlled
    agent profiles show that joint optimization improves
    provider profit by 2.83\%, 26.43\%, and 20.53\% over
    verification-free, mandatory-verification, and premium-only
    policies, respectively. Joint optimization becomes particularly
    valuable under compute scarcity and tight deadlines, remaining
    profitable when decoupled optimization admits no workflows.
    Both schedulers handle up to 50 workflows and 535 tasks,
    with PQGS-R improving profit over Basic PQGS by up to
    17.47\% and requiring at most 4.23~s across the evaluated
    instances.

\end{itemize}

The remainder of this paper is organized as follows.
Section~\ref{sec:related_work} reviews related work.
Section~\ref{sec:system} presents the system model and
problem formulation. Section~\ref{sec:pqgs} develops
the scheduling algorithms. Section~\ref{sec:evaluation}
presents numerical results, and
Section~\ref{sec:conclusion} concludes the paper.

\section{Related Work}
\label{sec:related_work}

\noindent\textbf{Cloud Resource Management and Service Provisioning.}
Cloud and edge resource management has been extensively studied
from economic and operational perspectives~\cite{JenningsStadler2015CloudResourceManagement},
including market-based allocation~\cite{NguyenEtAl2018EdgeMarket,NguyenEtAl2019FogMarket},
joint pricing and provisioning~\cite{NguyenEtAl2025EdgePricing},
and service placement under uncertainty~\cite{ChengEtAl2024ResilientPlacement}.
Related studies address heterogeneous task scheduling, elastic
workflow execution, deadline-constrained cost optimization,
and QoS-aware service composition~\cite{TopcuogluEtAl2002HEFT,MaoHumphrey2014WorkflowScheduling,ChengEtAl2025PathAwareScheduling,WangEtAl2023QoSComposition}.
Particularly relevant, Zhao et al.~\cite{ZhaoEtAl2021ProfitScheduling}
jointly optimize admission and resource scheduling to maximize
cloud analytics service profit under accuracy--performance
tradeoffs. We extend this economic perspective to agentic
workflows, where optional verification changes both delivered
quality and execution structure.

\noindent\textbf{LLM Serving and Resource Allocation.}
Existing LLM serving systems improve inference efficiency through
memory management, dynamic scheduling, and prefill--decode
disaggregation~\cite{KwonEtAl2023PagedAttention,SunEtAl2024Llumnix,ZhongEtAl2024DistServe}.
Other studies address SLO-aware execution~\cite{HongEtAl2025SOLA},
distributed inference scheduling~\cite{JinLiGregory2026GenSched},
and heterogeneous GPU resource allocation~\cite{JiangEtAl2025HeterogeneousGPU,2026arXiv260407472C}.
Complementary to inference-level resource management, we optimize
agent configurations that determine the workloads to be scheduled.

\noindent\textbf{Quality-Aware Model Selection and Verification.}
Model routing and cascading exploit heterogeneous LLM capabilities
to improve quality--cost tradeoffs~\cite{ChenEtAl2023FrugalGPT,DingEtAl2024HybridLLM,OngEtAl2025RouteLLM}.
AutoMix~\cite{AggarwalEtAl2024AutoMix} incorporates verification
into cascading, while Dekoninck et al.~\cite{UnifiedRoutingCascading2024}
unify routing and cascading. Batch-level routing under cost and
capacity constraints is studied in~\cite{MarkovicVoronovEtAl2026RobustRouting}.
Verification and inference-time computation are alternatives
to stronger primary models~\cite{CobbeEtAl2021Verifiers,SnellEtAl2025TestTimeCompute}, but their effectiveness varies across tasks and model combinations, and quality improvement is not guaranteed~\cite{HuangEtAl2024SelfCorrection,LuEtAl2026Verification,VenkataramaniEtAl2026MASProVe}.
Rather than designing verification mechanisms, we investigate
their economic value under workflow-level QoS and shared-resource
constraints.

\noindent\textbf{Agentic Workflow Orchestration.}
Recent studies address workflow generation, agent configuration,
and model selection~\cite{ZhugeEtAl2024GPTSwarm,ZhangEtAl2025AFlow,YueEtAl2025MasRouter},
inter-agent communication~\cite{JiangEtAl2026AgenticTokenCom},
and workflow-aware execution and scheduling~\cite{ZhengEtAl2024SGLang,PagonasEtAl2025Cortex,ZhangEtAl2026AgentServe}.
Closely related, Song et al.~\cite{SongEtAl2026MultiLLMAgentic}
jointly optimize agent selection and resource allocation for
energy-efficient workflows with retries, while
DARCS~\cite{DevarajEtAl2026DARCS} addresses deadline- and
reliability-constrained scheduling.
Dyserve~\cite{QianEtAl2026Dyserve} coordinates model selection,
verification policies, and backend assignment to improve serving
performance. Our focus instead is the economic value of optional
verification across competing revenue-generating workflows.

\noindent\textbf{Distinction from Prior Work.}
Our work connects profit-aware cloud resource management,
quality-aware agent selection, and agentic workflow scheduling.
Unlike routing and cascading with independently evaluated
requests, or workflow scheduling with fixed capability
configurations, optional verification changes both delivered
quality and the execution structure that subsequently competes
for shared resources. Moreover, revenue is determined by
workflow-level service requirements rather than task-level
quality. This coupling creates economic decisions that cannot
generally be reduced to capability selection followed by
scheduling. We show that increasing verification charges
favors lower nominal verification expenditure, whereas
tightening quality requirements can induce nonmonotonic
verification usage even without admission changes or resource
contention. We further establish that capability allocation
and scheduling can be safely decoupled only under specific
conditions and that decoupling can otherwise incur
arbitrarily large profit losses despite exact optimization
of both stages.

\section{System Model and Problem Formulation}
\label{sec:system}

\begin{figure}[!t]
    \centering
    \includegraphics[width=\columnwidth]{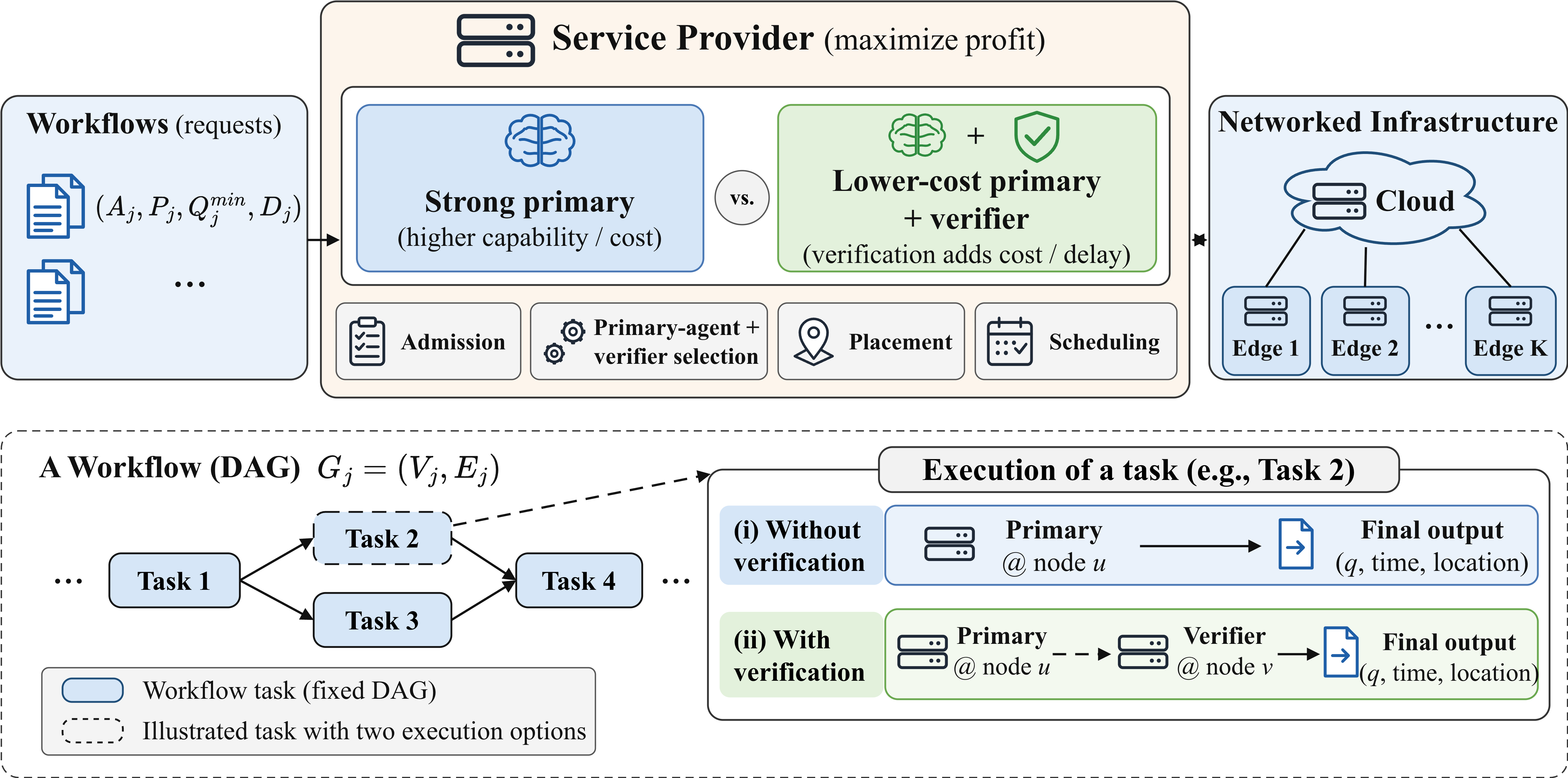}
    \caption{Networked agentic AI services with joint workflow admission, primary-agent selection, optional verification, placement, and scheduling over shared infrastructure.}
    \label{fig:system_model}
\end{figure}

\subsection{Agentic Service Model}
We consider a multi-tenant agentic AI service provider operating a set $\mathcal{N}$ of heterogeneous, distributed computing nodes, where node $n$ has compute capacity $R_n$. The provider serves a set $\mathcal{J}$ of workflow requests. Request $j\in\mathcal{J}$ arrives at time $A_j$ and yields revenue $P_j$ if admitted and completed by its absolute deadline $D_j$ while satisfying a minimum quality requirement $Q_j^{\min}$. Fig.~\ref{fig:system_model} illustrates the provider's capability-allocation and scheduling decisions.

Each workflow is represented by a directed acyclic graph (DAG) $\mathcal{G}_j=(\mathcal{V}_j,\mathcal{E}_j)$, where $\mathcal{V}_j$ is its task set and $(i,k)\in\mathcal{E}_j$ indicates that task $k$ requires the output of task $i$~\cite{PagonasEtAl2025Cortex,DevarajEtAl2026DARCS}.

We consider a deterministic planning horizon of $T$ slots, each of duration $\Delta$ seconds, with time boundaries $\{0,\ldots,T\}$ and occupancy slots $\mathcal{T}=\{0,\ldots,T-1\}$. Workflow requests and their parameters are known when constructing the schedule. All scheduling times are expressed in slot units, with $0\le A_j\le D_j\le T$. Arrival times restrict execution availability rather than represent online revelation of requests. Processing durations are positive integer numbers of slots, obtained by rounding physical durations upward. Executions are nonpreemptive. For common-arrival batch scheduling, $A_j=0$ for all $j$.

Task $(j,i)$ can employ a primary agent configuration $a\in\mathcal{A}_{ji}$, representing a task-compatible execution implementation characterized by its underlying model and execution policy. At node $n$, configuration $a$ has processing duration $p_{jia}^{n}$, compute requirement $r_{jia}^{n}$, expected output quality $q_{jia}\in[0,1]$, and model-usage cost $c_{jia}^{\rm M}$. Let $\kappa_n$ denote the infrastructure price per unit of compute capacity per second. The infrastructure cost is
\begin{equation}
    c_{jia}^{\rm C,n}
    =\kappa_n r_{jia}^{n}p_{jia}^{n}\Delta.
    \label{eq:primary_compute_cost}
\end{equation}
Let $\mathcal{N}_{jia}^{\rm P}\subseteq\mathcal{N}$ denote the nodes supporting configuration $a$ with $r_{jia}^{n}\le R_n$. Temporal feasibility is subsequently enforced through admissible start times.

Tasks may invoke shared tools $r\in\mathcal{K}$, such as search services, databases, or code-execution environments. Let $h_{jir}$ and $m_{jir}$ denote the resource demand and billable usage of task $(j,i)$ for tool $r$, respectively, $H_r$ its aggregate capacity over the horizon, and $c_r^{\rm T}$ its unit usage price. Resource demand and billable usage need not have identical units. Both are task-dependent but configuration-independent.

\subsection{Primary and Verifier Agents}

After primary execution, the provider may assign the task output to a verifier $b\in\mathcal{B}_{jia}$. Verification represents a prescribed post-processing operation that produces or selects the final usable task output, potentially through checking, correction, or refinement. Let $q_{jiab}^{\rm V}\in[0,1]$ denote the expected quality of this output. Both $q_{jia}$ and $q_{jiab}^{\rm V}$ are profiled or prescribed parameters, and $q_{jiab}^{\rm V}$ need not exceed $q_{jia}$, reflecting task- and pair-dependent verification effectiveness~\cite{VenkataramaniEtAl2026MASProVe,LuEtAl2026Verification}.

At node $n$, verification has processing duration $p_{jiab}^{\rm V,n}$, compute requirement $r_{jiab}^{\rm V,n}$, model-usage cost $c_{jiab}^{\rm V}$, and infrastructure cost
\begin{equation}
    c_{jiab}^{\rm VC,n}
    =\kappa_n r_{jiab}^{\rm V,n}
    p_{jiab}^{\rm V,n}\Delta.
    \label{eq:verifier_compute_cost}
\end{equation}
Let $\mathcal{N}_{jiab}^{\rm V}\subseteq\mathcal{N}$ denote the nodes supporting verifier $b$ with $r_{jiab}^{\rm V,n}\le R_n$. Verification decisions are made during scheduling rather than adaptively after observing individual primary outputs. All operations within verification are included in its execution profile, with no separately modeled tool demand.
All resource demands, capacities, and monetary costs are nonnegative, processing durations are positive, and $Q_j^{\min}\in[0,1]$.

When executions occur at different nodes, intermediate outputs must be transferred. Let $s_{ji}$ denote the task-output size in bits, assumed unchanged by verification. Let $\ell_{nn'}$ and $B_{nn'}>0$ denote the fixed path latency in seconds and effective transmission rate in bits per second from node $n$ to $n'$, respectively. The transfer delay in slot units is
\begin{equation}
    d_{ji}^{nn'}=
    \begin{cases}
        0, & n=n',\\[2pt]
        \dfrac{\ell_{nn'}+s_{ji}/B_{nn'}}{\Delta},
        & n\neq n'.
    \end{cases}
    \label{eq:comm_delay}
\end{equation}
Communication delays may be fractional in slot units; integer execution start times implicitly enforce the required upward rounding. Transmission rates are prescribed parameters rather than jointly allocated link resources. Communication affects execution delays but is not separately monetized.

%%%%%%%%%%%%%%%%%%%%%%%%%%%%%%%%%
\subsection{Admission, Agent Selection, and Scheduling}

For feasible primary and verifier configurations and nodes,
define the admissible start-time sets
\begin{align}
    \mathcal{T}_{jia}^{\rm P,n}
    &=\{t\in\mathcal{T}:t\ge A_j,\;
    t+p_{jia}^{n}\le T\},
    \label{eq:primary_start_set}\\
    \mathcal{T}_{jiab}^{\rm V,n}
    &=\{t\in\mathcal{T}:t\ge A_j,\;
    t+p_{jiab}^{\rm V,n}\le T\}.
    \label{eq:verifier_start_set}
\end{align}
Scheduling variables and associated sums are restricted to
admissible configurations, nodes, and start times, with
unsupported indicators interpreted as zero.

\noindent\textbf{Primary and verifier selection.}
Let $y_j\!\in\!\{0,1\}$ indicate workflow admission.
Let $x_{jiant},z_{jiabnt}\in\{0,1\}$ indicate that
task $(j,i)$ starts primary configuration $a$ or
its associated verifier $b$, respectively, at node
$n$ and time $t$.
Each task of an admitted workflow executes exactly
one primary configuration:
\begin{equation}
    \sum_{a,n,t}x_{jiant}=y_j,\quad \forall j,i.
    \label{eq:assignment}
\end{equation}
Define the configuration and placement indicators
\begin{align}
    &X_{jia}\triangleq\sum_{n,t}x_{jiant}, \quad
    X_{jian}^{\rm N}\triangleq\sum_t x_{jiant},\\
    &Z_{jiab}\triangleq\sum_{n,t}z_{jiabnt}, \quad
    Z_{jiabn}^{\rm N}\triangleq\sum_t z_{jiabnt}.
\end{align}
The primary start and completion times are
\begin{align}
    S_{ji}^{\rm P}&=\sum_{a,n,t}t x_{jiant},\\
    C_{ji}^{\rm P}&=\sum_{a,n,t}
    (t+p_{jia}^{n})x_{jiant}.
    \label{eq:primary_times}
\end{align}
At most one verifier is selected per admitted task,
consistently with its primary configuration:
\begin{align}
    \sum_{a,b}Z_{jiab}
    &\le y_j,\quad \forall j,i,
    \label{eq:at_most_one_verifier}\\
    \sum_{b\in\mathcal{B}_{jia}}Z_{jiab}
    &\le X_{jia},\quad \forall j,i,a.
    \label{eq:verifier_primary_consistency}
\end{align}
Define the verification indicator
$V_{ji}\triangleq\sum_{a,b}Z_{jiab}$ and the
verifier start and completion times
\begin{align}
    S_{ji}^{\rm V}&=\sum_{a,b,n,t}t z_{jiabnt},\\
    C_{ji}^{\rm V}&=\sum_{a,b,n,t}
    (t+p_{jiab}^{\rm V,n})z_{jiabnt}.
    \label{eq:verifier_times}
\end{align}

\noindent\textbf{Verification precedence.}
For each feasible primary--verifier node pair, including
colocated execution, let $u_{jiabnn'}\in\{0,1\}$ indicate
joint selection of primary configuration $a$ at node $n$
and verifier $b$ at node $n'$:
\begin{equation}
\begin{aligned}
    u_{jiabnn'}&\le X_{jian}^{\rm N},\quad
    u_{jiabnn'}\le Z_{jiabn'}^{\rm N},\\
    u_{jiabnn'}&\ge
    X_{jian}^{\rm N}+Z_{jiabn'}^{\rm N}-1.
\end{aligned}
    \label{eq:verification_node_pair}
\end{equation}
Verification follows primary completion and output transfer:
\begin{equation}
    S_{ji}^{\rm V}\ge C_{ji}^{\rm P}
    + \!\! \sum_{a,b,n,n'} \!\! d_{ji}^{nn'}u_{jiabnn'}
    -M^{\rm V}(1-V_{ji}).
    \label{eq:verification_precedence}
\end{equation}
Since $C_{ji}^{\rm P}\le T$ and all verifier-related
indicators and times vanish when $V_{ji}=0$,
$M^{\rm V}=T$ is sufficient.

\noindent\textbf{Final-output time and location.}
Let $F_{ji}\!\in\![0,T]$ denote the availability time of the
final usable output, equal to primary completion without
verification and verifier completion otherwise:
\begin{align}
    C_{ji}^{\rm P}\le F_{ji}
    &\le C_{ji}^{\rm P}+TV_{ji},\\
    C_{ji}^{\rm V}-T(1-V_{ji})\le F_{ji}
    &\le C_{ji}^{\rm V}+T(1-V_{ji}).
    \label{eq:final_completion}
\end{align}
Define the aggregate placement indicators
\begin{align}
    X_{jin}^{\rm N}\triangleq\sum_aX_{jian}^{\rm N},
    \quad
    Z_{jin}^{\rm N}\triangleq\sum_{a,b}Z_{jiabn}^{\rm N}.
\end{align}
The final-output location indicator
$W_{jin}^{\rm F}\in\{0,1\}$ satisfies
\begin{align}
    W_{jin}^{\rm F}
    &\ge X_{jin}^{\rm N}-V_{ji},
    \label{eq:final_node_primary}\\
    W_{jin}^{\rm F}
    &\ge Z_{jin}^{\rm N},
    \label{eq:final_node_verifier}\\
    \sum_n W_{jin}^{\rm F}
    &=y_j.
    \label{eq:one_final_node}
\end{align}
Thus, the final output resides at the primary node
without verification and at the verifier node otherwise.

\noindent\textbf{Workflow precedence.}
For each dependency $(i,k)\in\mathcal{E}_j$ and attainable
node pair, let $v_{jiknn'}\in\{0,1\}$ indicate that task
$i$ produces its final output at node $n$ and task $k$
executes its primary agent at node $n'$:
\begin{equation}
\begin{aligned}
    &v_{jiknn'}\le W_{jin}^{\rm F},\quad
    v_{jiknn'}\le X_{jkn'}^{\rm N},\\
    &v_{jiknn'}\ge
    W_{jin}^{\rm F}+X_{jkn'}^{\rm N}-1.
\end{aligned}
\label{eq:dependency_node_pair}
\end{equation}
Each successor waits for its predecessors' final outputs
and required transfers:
\begin{equation}
    S_{jk}^{\rm P} \!\ge\! F_{ji}
    \!+\!\! \sum_{n,n'}\! d_{ji}^{nn'} \!v_{jiknn'}
    \!-\! M^{\rm D}(1\!-\!y_j),
    \forall j, (i,k) \!\in\! \mathcal{E}_j.\!\!\!
    \label{eq:dag_precedence}
\end{equation}
For rejected workflows, all execution times, final-output
times, and node-pair indicators vanish; hence,
$M^{\rm D}=T$ is sufficient.

\subsection{Resource and QoS Constraints}

\noindent\textbf{Compute and tool capacities.}
Primary and verifier executions compete for the compute capacity $R_n$ of node $n$. An execution starting at $\tau$ occupies its assigned resources throughout $[\tau,\tau\!+\!p)$, where $p$ is its processing duration. Consequently,
\begin{align}
    &\sum_{j,i,a}r_{jia}^{n}
    \!\!\!\sum_{\tau:\tau \le t<\tau+p_{jia}^{n}}\!\!\!\!
    x_{jian\tau}
    \nonumber\\
    &\quad\;  +\!\!\! \sum_{j,i,a,b}\! r_{jiab}^{\rm V,n}
    \!\!\!\!\! \sum_{\tau:\tau \le t<\tau+p_{jiab}^{\rm V,n}}
    \!\!\!\!\!\! z_{jiabn\tau}
    \!\le\! R_n,
    \; \forall n\!\in\!\mathcal{N},\;t\!\in\!\mathcal{T}.
    \label{eq:compute_capacity}
\end{align}
Shared tools are represented by aggregate service quotas:
\begin{equation}
    \sum_{j\in\mathcal{J}}
    \sum_{i\in\mathcal{V}_j}
    h_{jir}y_j\le H_r,
    \quad \forall r\in\mathcal{K}.
    \label{eq:tool_capacity}
\end{equation}
This constraint limits total tool demand over the horizon rather than instantaneous tool-call concurrency.

\noindent\textbf{Workflow quality.}
Let $\omega_{ji}\ge0$ denote the contribution weight of task $(j,i)$, with $\sum_{i\in\mathcal{V}_j}\omega_{ji}=1$. We define the workflow-quality surrogate as
\begin{equation}
    Q_j\!=\!
    \sum_{i\in\mathcal{V}_j}\omega_{ji}
    \Big[
    \sum_a q_{jia}X_{jia}
    \!+\!\sum_{a,b}
    (q_{jiab}^{\rm V}-q_{jia})Z_{jiab}
    \Big].
    \label{eq:workflow_quality}
\end{equation}
When verification is selected, the primary-only quality is replaced by the corresponding post-verification quality. Every admitted workflow must satisfy
\begin{equation}
    Q_j\ge Q_j^{\min}y_j,
    \quad \forall j\in\mathcal{J}.
    \label{eq:quality_requirement}
\end{equation}
The weighted metric represents an application-specific
service-quality score rather than the probability of
successful end-to-end execution. It does not explicitly
model inter-task error propagation or correlated failures.
Task weights can reflect relative task importance and may
be calibrated using workflow-level evaluations. The
framework assumes that task-level configuration qualities
and workflow weights are profiled or specified by the
service provider; learning or calibrating these quantities
is outside the scope of this work. Quality is imposed as
a service requirement because exceeding $Q_j^{\min}$ does
not increase revenue in the considered service model.

\noindent\textbf{Workflow deadlines.}
Let $\mathcal{V}_j^{\rm term}\subseteq\mathcal{V}_j$ denote the terminal tasks of workflow $j$. We impose
\begin{equation}
    F_{ji}\le D_j+T(1-y_j),
    \quad \forall j,\;i\in\mathcal{V}_j^{\rm term}.
    \label{eq:deadline}
\end{equation}
Since every task in a finite DAG has a path to a terminal task, \eqref{eq:dag_precedence} and \eqref{eq:deadline} ensure timely completion of all executions of an admitted workflow.

\subsection{Profit Maximization}

The primary execution and tool costs are
\begin{align}
    C^{\rm P}
    =\sum_{j,i,a,n,t}
    (c_{jia}^{\rm M}+c_{jia}^{\rm C,n})x_{jiant}
    +\sum_{j,i,r}c_r^{\rm T}m_{jir}y_j,
    \label{eq:primary_cost}
\end{align}
where tool usage is charged once for each task of an admitted workflow. The verification cost is
\begin{equation}
    C^{\rm V}
    =\sum_{j,i,a,b,n,t}
    (c_{jiab}^{\rm V}+c_{jiab}^{\rm VC,n})z_{jiabnt}.
    \label{eq:verification_cost}
\end{equation}
Model-usage charges are distinct from infrastructure costs; for self-hosted models without separate usage charges, the corresponding model-usage cost is set to zero.

The provider solves the following mixed-integer linear program (MILP):
\begin{align}
    \mathrm{(P1)}\;\;
    \max\;&
    \sum_{j\in\mathcal{J}}P_jy_j-C^{\rm P}-C^{\rm V}
    \label{prob:P1}\\
    \mathrm{s.t.}\;&
    \eqref{eq:assignment}-\eqref{eq:deadline},
    \nonumber\\
    &0\le F_{ji}\le T,\quad \forall j,i,
    \nonumber\\
    &x_{\!jiant},z_{\!jiabnt},u_{\!jiabnn'},
    W_{\!jin}^{\rm F},v_{\!jiknn'},y_j\!\in\!\{0,1\}.
    \nonumber
\end{align}
All binary variables are defined over their feasible index sets, and $F_{ji}$ is continuous. Configuration, placement, and verification indicators, execution times, workflow qualities, and cost terms are auxiliary linear expressions rather than independent decision variables.

Problem~\eqref{prob:P1} jointly determines which workflows to admit, which primary and verifier capabilities to employ, and where and when their executions take place. Its distinguishing feature is that capability allocation determines both delivered quality and the execution requirements competing for shared resources. We solve tractable instances using Gurobi and develop scalable scheduling algorithms in Section~\ref{sec:pqgs}.

\subsection{Computational Hardness and Structural Properties}
\label{sec:structural_properties}

\noindent\textbf{Theorem 1 (Computational Hardness).}
Problem \textbf{(P1)} is NP-hard even with single-task
workflows, one primary configuration per task, no
verification, one computing node, one scheduling slot,
and only one potentially binding tool-capacity constraint.

Let $\alpha_{\rm V}\!\geq\!0$ scale only verifier-model charges,
i.e., $c_{jiab}^{\rm V}(\alpha_{\rm V})
\!=\! \alpha_{\rm V}c_{jiab}^{\rm V}(1)$,
with all other parameters and the feasible set unchanged.
For a solution $\boldsymbol{\chi}$ in the feasible set
$\mathcal X$ of \textbf{(P1)}, define its nominal
verifier-model expenditure as
\begin{equation}
    H(\boldsymbol{\chi})
    =
    \sum_{j,i,a,b,n,t}
    c_{jiab}^{\rm V}(1)z_{jiabnt}.
    \label{eq:nominal_verification_expenditure}
\end{equation}
Let $G(\boldsymbol{\chi})$ denote revenue minus all
operating costs except verifier-model charges. Then
\begin{equation}
    \Pi^\star(\alpha_{\rm V})
    =
    \max_{\boldsymbol{\chi}\in\mathcal X}
    \left\{
    G(\boldsymbol{\chi})
    -\alpha_{\rm V}H(\boldsymbol{\chi})
    \right\}.
    \label{eq:parametric_profit}
\end{equation}

\noindent\textbf{Theorem 2 (Economic Response to
Verification Charges).}
For any $0\leq\alpha_1<\alpha_2$, let
$\boldsymbol{\chi}_k^\star$ be an arbitrary optimal
solution at $\alpha_k$, and define
$H_k=H(\boldsymbol{\chi}_k^\star)$, $k=1,2$.
Then:

\begin{enumerate}
    \item \emph{Profit structure:}
    $\Pi^\star(\alpha_{\rm V})$ is nonincreasing,
    convex, and piecewise linear.

    \item \emph{Expenditure monotonicity:} $H_2 \!\leq\! H_1$.
    % \begin{equation}
    %     H_2\leq H_1.
    %     \label{eq:verification_expenditure_monotonicity}
    % \end{equation}
    Under uniform positive nominal per-stage charges,
    the optimal number of verification stages is also
    nonincreasing.

    \item \emph{Profit-loss bounds:}
    \begin{align}
        (\alpha_2\!-\!\alpha_1)H_2
        \leq
        \Pi^\star(\alpha_1)\!-\!\Pi^\star(\alpha_2)
        \leq (\alpha_2\!-\!\alpha_1)H_1.
        \label{eq:verification_profit_bounds}
    \end{align}

    \item \emph{Marginal profit sensitivity:}
    At every differentiable interior point, $\frac{d\Pi^\star(\alpha_{\rm V})} {d\alpha_{\rm V}} =-H(\boldsymbol{\chi}^\star)$,
    % \begin{equation}
    %     \frac{d\Pi^\star(\alpha_{\rm V})}
    %     {d\alpha_{\rm V}}
    %     =-H(\boldsymbol{\chi}^\star),
    %     \label{eq:verification_profit_derivative}
    % \end{equation}
    for any corresponding optimal solution
    $\boldsymbol{\chi}^\star$.

    \item \emph{Expenditure stability:}
    If $H_1=H_2=h$, then $\Pi^\star$ is affine on
    $[\alpha_1,\alpha_2]$ with slope $-h$, and every
    optimal solution at
    $\alpha_{\rm V}\in(\alpha_1,\alpha_2)$
    has nominal expenditure $h$.

    \item \emph{Verification elimination:}
    Suppose all nominal verifier-model charges are
    strictly positive and a feasible solution employing
    verification exists. Let $\Pi_{\rm NV}^\star$
    denote the optimal verification-free profit and define
    \begin{equation}
        \alpha_{\rm crit}
        =
        \max_{\substack{
        \boldsymbol{\chi}\in\mathcal X\\
        H(\boldsymbol{\chi})>0}}
        \frac{G(\boldsymbol{\chi})-\Pi_{\rm NV}^\star}
        {H(\boldsymbol{\chi})}.
        \label{eq:verification_elimination_threshold}
    \end{equation}
    For every nonnegative $\alpha_{\rm V}>\alpha_{\rm crit}$,
    every optimal solution is verification-free and
    $\Pi^\star(\alpha_{\rm V})=\Pi_{\rm NV}^\star$.
\end{enumerate}

Theorem~2 quantifies the provider's economic exposure to
verification charges. Expenditure stability identifies
intervals of constant marginal profit sensitivity, while
the elimination threshold identifies when verification
ceases to be economically beneficial. Expenditure monotonicity
concerns nominal expenditure $H(\boldsymbol{\chi})$, not
realized expenditure $\alpha_{\rm V}H(\boldsymbol{\chi})$,
and applies only to optimal solutions.

\medskip
Let $\mathcal X(\theta)$ and $\Pi^\star(\theta)$
denote the feasible set and optimal profit of
\textbf{(P1)} under a common minimum workflow-quality
requirement $Q_j^{\min}=\theta\in[0,1]$ for all
$j\in\mathcal J$, with all other parameters fixed.

\noindent\textbf{Theorem 3 (Economic Response to
Quality Requirements).}
The following properties hold:

\begin{enumerate}
    \item \emph{Profit monotonicity:}
    For any $0\leq\theta_1\leq\theta_2\leq1$,
    \begin{equation}
        \Pi^\star(\theta_2)\leq\Pi^\star(\theta_1).
        \label{eq:quality_profit_monotonicity}
    \end{equation}
    Moreover, $\Pi^\star(\theta)$ is piecewise constant
    with finitely many possible discontinuities.

    \item \emph{Nonmonotonic verification response:}
    The optimal number of verification stages need not
    be monotonic in $\theta$, even with uniform positive
    verifier-model charges, fixed admission, and sufficient
    compute and tool capacities. This can occur for a
    single-task workflow with unique optimal capability
    selections at the considered quality thresholds.
\end{enumerate}

Theorems~2 and~3 reveal contrasting economic responses
to verification charges and quality requirements.
Increasing verification charges favors lower nominal
verification expenditure, whereas tightening quality
requirements can alternately favor verification and
stronger primary execution. Thus, optimal verification
usage need not vary monotonically with required quality.

\medskip
Consider the Decoupled policy, which first minimizes a
quality-constrained capability-cost lower bound independently
for each workflow and then solves \textbf{(P1)} with the
selected primary and verifier identities fixed.
Let $\mathcal J_Q$ denote the workflows admitting at least
one quality-feasible capability configuration. For each
$j\in\mathcal J_Q$, define
\begin{align}
    \underline C_j^\star
    =\min_{\mathbf o_j}\quad&
    \sum_{i\in\mathcal V_j}
    \big[\underline c_{ji}(o_{ji})+c_{ji}^{\rm T}\big]
    \\
    \mathrm{s.t.}\quad&
    \sum_{i\in\mathcal V_j}
    \omega_{ji}q_{ji}(o_{ji})
    \geq Q_j^{\min},
    \\
    &o_{ji}\in\mathcal O_{ji},
    \quad\forall i\in\mathcal V_j,
    \label{eq:quality_constrained_cost_bound}
\end{align}
where the option sets and cost bounds are defined in
Section~\ref{sec:pqgs}. The admission relaxation
\begin{align}
    U^\star=\max_{\mathbf y}\quad&
    \sum_{j\in\mathcal J_Q}
    (P_j-\underline C_j^\star)y_j
    \\
    \mathrm{s.t.}\quad&
    \sum_{j\in\mathcal J_Q}
    \sum_{i\in\mathcal V_j}
    h_{jir}y_j\leq H_r,
    \quad\forall r\in\mathcal K,
    \\
    &y_j\in\{0,1\},
    \quad\forall j\in\mathcal J_Q
    \label{eq:admission_relaxation}
\end{align}
retains aggregate tool capacities but omits temporal
compute and scheduling constraints.

\noindent\textbf{Theorem 4 (Optimality and Limitations
of Decoupled Capability Allocation).}
Let $\Pi_{\rm Joint}^\star$ and $\Pi_{\rm Dec}^\star$
denote the optimal profits of \textbf{(P1)} and
Decoupled, respectively, with both stages of Decoupled
solved exactly. Then:

\begin{enumerate}
    \item \emph{Profit bounds:}
    \begin{equation}
        \Pi_{\rm Dec}^\star
        \leq\Pi_{\rm Joint}^\star
        \leq U^\star.
        \label{eq:joint_decoupled_profit_bounds}
    \end{equation}

    \item \emph{Sufficient condition for equivalence:}
    If an optimal admission vector of
    \eqref{eq:admission_relaxation} admits a feasible
    schedule using the Stage-1 configurations of
    Decoupled and attaining their respective workflow-cost
    lower bounds $\underline C_j^\star$, then
    \begin{equation}
        \Pi_{\rm Dec}^\star
        =\Pi_{\rm Joint}^\star
        =U^\star.
        \label{eq:joint_decoupled_equivalence}
    \end{equation}

    \item \emph{Worst-case coordination loss:}
    For any $L>0$, there exists an instance of
    \textbf{(P1)} with one single-task workflow and
   a single computing node such that
    \begin{equation}
        \Pi_{\rm Dec}^\star=0,\quad
        \Pi_{\rm Joint}^\star\geq L.
        \label{eq:decoupled_worst_case}
    \end{equation}
    Hence, Decoupled admits no strictly positive
    worst-case multiplicative approximation guarantee
    and can incur arbitrarily large additive profit losses.
\end{enumerate}

Theorem~4 identifies when independent capability selection
is economically sufficient and when joint optimization
becomes valuable. Decoupling incurs no profit loss when
the selected configurations jointly attain their cost
lower bounds for an optimal admission vector of
\eqref{eq:admission_relaxation}. Conversely, tight deadlines,
compute scarcity, and placement-dependent costs can prevent
such attainment or even eliminate profitable admission
opportunities despite exact optimization of both stages.
Section~\ref{sec:evaluation} examines these operating
regimes numerically.
The proofs of Theorems~1--4 are provided in Appendices A.1-A.4.
\section{Solution Approach}
\label{sec:pqgs}

The time-indexed MILP \textbf{(P1)} becomes computationally expensive as the number of workflows, agent configurations, computing nodes, and scheduling slots increases. We develop a profit- and QoS-aware greedy scheduler (PQGS) that retains the capability-allocation and scheduling decisions of \textbf{(P1)} without solving a joint MILP. PQGS constructs quality-feasible primary/verifier configurations, prioritizes workflows by estimated profit and resource demand, and schedules their tasks over shared networked infrastructure. A bounded search explores alternative configurations using capacity-aware placement, while a randomized multi-policy restart extension (PQGS-R) explores alternative workflow orders and placement priorities.

\subsection{Task Configuration Selection}

For task $(j,i)$, define the candidate option set
\begin{equation}
    \mathcal{O}_{ji}^{0}
    \!=\! \{(a,\varnothing):a\!\in\!\mathcal{A}_{ji}\}
    \!\cup\!
    \{(a,b):a\!\in\!\mathcal{A}_{ji},
    b\!\in\!\mathcal{B}_{jia}\},
    \label{eq:pqgs_options}
\end{equation}
where $(a,\varnothing)$ and $(a,b)$ denote primary-only
and verified execution, with qualities
$q_{ji}(a,\varnothing)=q_{jia}$ and
$q_{ji}(a,b)=q_{jiab}^{\rm V}$, respectively.
The admissible set $\mathcal{O}_{ji}\subseteq
\mathcal{O}_{ji}^{0}$ excludes options without admissible
primary or required verifier executions.
Workflow $j$ is safely removed if
$\mathcal{O}_{ji}=\varnothing$ for any $i\in\mathcal V_j$.

\noindent\textbf{Option-cost and resource estimates.}
PQGS uses placement-independent cost lower bounds:
\begin{align}
    \underline c_{jia}^{\rm P}
    &=c_{jia}^{\rm M}
    +\min_{n\in\mathcal{N}_{jia}^{\rm P}}
    c_{jia}^{\rm C,n},
    \label{eq:pqgs_primary_cost_est}\\
    \underline c_{jiab}^{\rm V}
    &=c_{jiab}^{\rm V}
    +\min_{n\in\mathcal{N}_{jiab}^{\rm V}}
    c_{jiab}^{\rm VC,n}.
    \label{eq:pqgs_verifier_cost_est}
\end{align}
The estimated option cost is
\begin{equation}
    \underline c_{ji}(o)=
    \begin{cases}
        \underline c_{jia}^{\rm P},
        &o=(a,\varnothing),\\
        \underline c_{jia}^{\rm P}
        +\underline c_{jiab}^{\rm V},
        &o=(a,b).
    \end{cases}
    \label{eq:pqgs_option_cost}
\end{equation}
The configuration-independent tool cost is
\begin{equation}
    c_{ji}^{\rm T}
    =\sum_{r\in\mathcal{K}}c_r^{\rm T}m_{jir}.
    \label{eq:pqgs_tool_cost}
\end{equation}
Similarly, $\widehat r_{ji}(o)$ and
$\widehat\tau_{ji}(o)$ estimate compute work and
processing duration using independent node-wise minima.
These estimates omit communication delays and resource
waiting and need not be simultaneously attainable.
Their definitions are provided in Appendix J.1.
% Appendix~\ref{app:pqgs_option_estimates}.

\noindent\textbf{Quality screening and initialization.}
Throughout Section~\ref{sec:pqgs}, let $\epsilon=0$
for the exact-arithmetic algorithm and $\epsilon=10^{-9}$
for numerical comparisons explicitly involving $\epsilon$.
PQGS computes an upper bound on attainable workflow quality:
\begin{equation}
    Q_j^{\max}
    =\sum_{i\in\mathcal{V}_j}
    \omega_{ji}\max_{o\in\mathcal{O}_{ji}}q_{ji}(o)
    \label{eq:pqgs_max_quality}
\end{equation}
and removes workflow $j$ if
$Q_j^{\max}+\epsilon<Q_j^{\min}$.
Each task is initialized using
\begin{equation}
    o_{ji}\in
    \arg\min_{o\in\mathcal{O}_{ji}}^{\rm lex}
    \left(
        \underline c_{ji}(o),
        \widehat r_{ji}(o),
        \widehat\tau_{ji}(o),
        \kappa_{ji}(o)
    \right),
    \label{eq:pqgs_initial_option}
\end{equation}
where $\kappa_{ji}(o)$ is the deterministic option key.
Initialization considers both primary-only and verified
options.

\noindent\textbf{Quality-aware capability upgrades.}
For configuration $\mathbf{o}_j=(o_{ji})_{i\in\mathcal V_j}$,
define
\begin{equation}
    Q_j(\mathbf{o}_j)
    =\sum_{i\in\mathcal{V}_j}
    \omega_{ji}q_{ji}(o_{ji}).
    \label{eq:pqgs_quality}
\end{equation}
If $Q_j(\mathbf{o}_j)<Q_j^{\min}$, PQGS iteratively
upgrades task capabilities. For a substitution
$o\rightarrow o'$ at task $(j,i)$, define
\begin{align}
    \Delta Q_{ji}(o,o')
    &=\omega_{ji}[q_{ji}(o')-q_{ji}(o)],
    \label{eq:pqgs_dq}\\
    \Delta\underline C_{ji}(o,o')
    &=\underline c_{ji}(o')-\underline c_{ji}(o).
    \label{eq:pqgs_dc}
\end{align}
Among all substitutions satisfying $\Delta Q_{ji}>\epsilon$,
PQGS prioritizes those with
$\Delta\underline C_{ji}\leq\epsilon$ by increasing
incremental cost. If none exists, it maximizes
\begin{equation}
    \eta_{ji}^{\rm Q}(o,o')
    =
    \frac{\Delta Q_{ji}(o,o')}
    {\Delta\underline C_{ji}(o,o')}.
    \label{eq:pqgs_upgrade_score}
\end{equation}
Detailed ranking and tie-breaking rules are provided in Appendix J.1.
%Appendix~\ref{app:pqgs_option_estimates}.

The best eligible substitution is applied repeatedly until
$Q_j(\mathbf{o}_j)\geq Q_j^{\min}$ or no eligible
substitution remains. Proposition~1 establishes that,
in exact arithmetic, every workflow passing the empty-option
and quality screens attains the required configuration
quality within
$\sum_{i\in\mathcal V_j}(|\mathcal O_{ji}|\!-\!1)$
accepted upgrades. It also bounds the residual quality
deficit under numerical tolerances. The resulting
configuration need not be minimum-cost or schedulable
and serves as the initial candidate for subsequent search.

\subsection{Workflow Priority}

For an initial configuration $\mathbf{o}_j$, define
the tool cost, estimated operating cost, profit margin,
compute work, and tool demand as
% \begin{align*}
%     C_j^{\rm tool}
%     &=\sum_{i\in\mathcal V_j}c_{ji}^{\rm T},\\
%     \widehat C_j
%     &=C_j^{\rm tool}
%     +\sum_{i\in\mathcal V_j}\underline c_{ji}(o_{ji}),\\
%     \widehat M_j
%     &=P_j-\widehat C_j,\\
%     \widehat R_j
%     &=\sum_{i\in\mathcal V_j}\widehat r_{ji}(o_{ji}),\\
%     \widehat H_j
%     &=\sum_{i\in\mathcal V_j}\sum_{r\in\mathcal K}h_{jir}.
% \end{align*}
\begin{align*}
    &C_j^{\rm tool}
    \!=\!\sum_{i\in\mathcal V_j}c_{ji}^{\rm T},\;\;
    \widehat C_j
    \!=\!C_j^{\rm tool}
    \!+\!\sum_{i\in\mathcal V_j}\underline c_{ji}(o_{ji}),\\
    &\widehat M_j
    \!=\!P_j\!-\!\widehat C_j,\;\;
    \widehat R_j
    \!=\!\sum_{i\in\mathcal V_j} \!\widehat r_{ji}(o_{ji}),\;\;
    \widehat H_j
    \!=\!\sum_{i\in\mathcal V_j}\! \sum_{r\in\mathcal K}h_{jir}.
\end{align*}
Using the positive normalization constants
$R^{\rm av}\!\!=\!\!T\!\sum_{n\in\mathcal N}\!R_n$ and
$H^{\rm av}\!=\!\sum_{r\in\mathcal K}\!H_r$,
the normalized workflow burden is
\begin{equation}
    \widehat W_j
    =
    \frac{\widehat R_j}{R^{\rm av}}
    +
    \frac{\widehat H_j}{H^{\rm av}}.
    \label{eq:pqgs_workflow_burden}
\end{equation}
This metric measures aggregate resource demand relative
to initial capacities rather than individual resource
bottlenecks.

\noindent\textbf{Profitability screening.}
Independently of the selected initial configuration,
define the workflow-cost lower bound
\begin{equation}
    \underline C_j
    =
    C_j^{\rm tool}
    +
    \sum_{i\in\mathcal V_j}
    \min_{o\in\mathcal O_{ji}}
    \underline c_{ji}(o).
    \label{eq:pqgs_workflow_cost_bound}
\end{equation}
For any feasible schedule realizing $\mathbf{o}_j$,
$\underline C_j\leq\widehat C_j\leq C_j$, where
$C_j$ is its realized operating cost.
PQGS removes workflow $j$ if
$P_j\leq\underline C_j+\epsilon$.
Proposition~1 establishes the safety of this screen
in exact arithmetic and bounds the optimal-profit
loss attributable to the numerical tolerance.

\noindent\textbf{Workflow ranking.}
PQGS balances estimated profitability against resource
consumption using
\begin{equation}
    \Gamma_j
    =
    \frac{\max\{\widehat M_j,0\}}
    {1+\widehat W_j}.
    \label{eq:pqgs_priority}
\end{equation}
Workflows passing the profitability screen remain
eligible with $\Gamma_j=0$ if $\widehat M_j\leq0$,
since alternative configurations may yield positive
realized profit.
Eligible workflows are sorted lexicographically by
$(-\Gamma_j,\widehat S_j,\operatorname{id}(j))$,
where $\widehat S_j$ denotes estimated deadline slack.
Thus, PQGS prioritizes larger profit-adjusted priorities,
followed by tighter estimated slack and workflow identifier.
The ordering is fixed before sequential scheduling.
Detailed slack calculations and implementation conventions
are provided in Appendix J.2. %Appendix~\ref{app:pqgs_workflow_priority}.

\subsection{Precedence-Aware Placement and Scheduling}

Basic PQGS processes workflows in priority order while
maintaining compute-resource calendars and residual tool
capacities. Previously admitted workflows retain their
committed schedules, while current placements remain
tentative until admission.

\noindent\textbf{Precedence-aware task ordering.}
For each configuration, PQGS estimates the latest start
time $LS_{ji}$ through a reverse topological recursion
using minimum processing durations. Ready tasks, whose
predecessors have all been scheduled, are ranked
lexicographically by
$(LS_{ji}-R_{ji},\operatorname{id}(i))$,
where $R_{ji}$ is the estimated ready time.
At each scheduling step, PQGS selects the task with
the smallest ranking key and updates the ready set
after placement. The ranking favors tighter estimated
slack and omits communication delays, which are
explicitly enforced during placement.

\noindent\textbf{Primary-agent placement.}
For task $(j,i)$ at node $n$, the earliest
precedence-feasible primary start is
\begin{equation}
    t_{ji}^{\rm P}(n)
    =
    \max\Big\{
    A_j,\,
    \max_{k:(k,i)\in\mathcal E_j}
    \big(F_{jk}+d_{jk}^{n_k^{\rm F}n}\big)
    \Big\},
    \label{eq:pqgs_earliest_primary}
\end{equation}
where $n_k^{\rm F}$ is predecessor $k$'s final-output
node and the inner maximum is omitted for source tasks.
PQGS retains the earliest capacity-feasible admissible
start at each eligible node. For primary-only options,
placements are ranked lexicographically by completion
time, operating cost, and deterministic identifiers.

\noindent\textbf{Joint primary--verifier placement.}
For a verified option $(a,b)$, PQGS retains at most
$K_{\rm P}$ primary placements according to the preceding
ranking rule and evaluates verifier placements satisfying
\begin{equation}
    S_{ji}^{\rm V}
    \geq C_{ji}^{\rm P}
    +d_{ji}^{n^{\rm P}n^{\rm V}},
    \label{eq:pqgs_earliest_verifier}
\end{equation}
together with execution-window and residual-capacity
constraints, including the tentative primary reservation.
Joint placements are ranked by verifier completion time,
combined execution cost, and deterministic tie-breaks.
Only the selected placement updates the tentative
resource calendars.

Joint placement accounts for the effect of primary
placement on verifier availability, communication delay,
and final-output completion. Downstream tasks depend on
the completion time and location of the verifier when
selected, and those of the primary otherwise.
Because the placement search is restricted, failure
to construct a schedule does not establish infeasibility
under \textbf{(P1)}.

\noindent\textbf{Tool feasibility and commitment.}
Before scheduling, PQGS checks
\begin{equation}
    \sum_{\hat j\in\mathcal{J}^{\rm A}}
    \sum_{i\in\mathcal{V}_{\hat j}}
    h_{\hat j i r}
    \leq H_r,\quad \forall r\in\mathcal{K},
    \label{eq:pqgs_tool_feasibility}
\end{equation}
where $\mathcal{J}^{\rm A}$ contains the committed
workflows and the tentative workflow. Since tool demand
is configuration-independent, insufficient tool capacity
cannot be resolved through capability substitutions.

Complete tentative schedules satisfy the assignment,
compatibility, execution-window, precedence, and shared
resource constraints but may violate workflow deadlines,
which are addressed by subsequent repair.
A schedule is eligible for commitment only if it satisfies
all constraints of \textbf{(P1)} and yields strictly
positive realized profit $P_j-C_j$, where $C_j$ includes
all actual execution and tool costs.
Only the selected schedule is committed; unsuccessful
trials and rejected workflows leave committed resources
unchanged. Detailed task-ordering recursions, placement
rules, and implementation conventions are provided in Appendix J.3.
\subsection{Bounded Configuration Search and Deadline Repair}

The initial configuration may be unprofitable or
unschedulable. PQGS therefore explores alternative
quality-feasible configurations and repairs deadline
violations within a shared evaluation budget, adapting
capability decisions to realized costs and scheduling
constraints.

\noindent\textbf{Bounded configuration search.}
Starting from the initial greedy configuration, PQGS
inserts unseen quality-feasible single-task substitutions
into a candidate queue after each configuration evaluation,
including failed attempts. Substitutions include primary-agent
changes, verifier additions or removals, and replacements
of primary--verifier pairs.
Candidates are ranked lexicographically by estimated
operating cost $\widehat C_j(\mathbf o_j)$, estimated
critical-path length $\widehat{\mathrm{CP}}_j(\mathbf o_j)$,
and deterministic configuration key
$\boldsymbol{\kappa}(\mathbf o_j)$.
Each extracted queue configuration receives one scheduling
attempt under the prescribed placement policy. Candidate
generation uses no estimated-profit filter.

Incomplete schedules are discarded. For a complete
schedule, define workflow completion time as
\begin{equation}
    T_j^{\rm end}
    =
    \max_{i\in\mathcal V_j^{\rm term}}F_{ji}.
    \label{eq:pqgs_completion}
\end{equation}
Deadline repair is invoked for complete schedules with
$T_j^{\rm end}>D_j$ when the evaluation budget permits.

\noindent\textbf{Deadline repair.}
PQGS constructs a realized repair path by backtracking
from the latest-completing terminal task through predecessors
with the latest output-arrival times, including communication
delays. This path is a heuristic precedence chain rather
than an exact resource-constrained critical path.

Repair explores quality-preserving single-task option
substitutions along this path. Each trial starts from
the same current tentative schedule and reschedules
the changed task and its descendants in topological
order, leaving all other placements unchanged. Define
\begin{align}
    \Delta T_j
    &=T_j^{\rm end,cur}-T_j^{\rm end,new},
    \label{eq:pqgs_repair_time}\\
    \Delta C_j
    &=C_j^{\rm new}-C_j^{\rm cur},
    \label{eq:pqgs_repair_cost}
\end{align}
using realized completion times and operating costs.
Among complete trials satisfying $\Delta T_j>0$,
PQGS prioritizes repairs with $\Delta C_j\leq\epsilon$
by increasing incremental cost. If none exists,
it maximizes
\begin{equation}
    \eta_j^{\rm D}
    =
    \frac{\Delta T_j}{\Delta C_j}.
    \label{eq:pqgs_deadline_score}
\end{equation}
The best eligible repair becomes the current schedule,
and the repair path is recomputed. Intermediate schedules
must satisfy all constraints of \textbf{(P1)} except
possibly the workflow deadline. Repair terminates when
the deadline is satisfied, no improving trial remains,
or the evaluation budget is exhausted.

\noindent\textbf{Evaluation budget and commitment.}
Configuration search and deadline repair share a finite
budget $B$ per workflow and restart: $N_j^{\rm conf}+N_j^{\rm rep}\leq B,$
where $N_j^{\rm conf}$ and $N_j^{\rm rep}$ count attempted
configuration evaluations and repair trials, including
failed and incomplete attempts.

Among the complete schedules returned by configuration
evaluation and deadline repair, PQGS selects a feasible,
strictly profitable schedule by decreasing realized
profit, increasing completion time, increasing realized
cost, and configuration key, in lexicographic order.
Only the selected schedule is committed; otherwise,
the workflow is rejected. Such rejection does not
establish infeasibility or unprofitability under
\textbf{(P1)}.

Algorithm~\ref{alg:pqgs} summarizes Basic PQGS in
exact arithmetic. Detailed candidate-generation,
repair-path, ranking, and budget-accounting rules
are provided in Appendix J.4. %Appendix~\ref{app:pqgs_repair}.
We use $K_{\rm P}=2$ and $B=64$ in the experiments.

%%%%%%%%%%%%%%%%%%%%%%%%%%%%%%%%%%
\begin{algorithm}[!t]
\caption{Profit- and QoS-Aware Greedy Scheduler (PQGS)}
\label{alg:pqgs}
\begin{algorithmic}[1]
    \Require Workflow and infrastructure parameters,
    placement limit $K_{\rm P}$, evaluation budget $B$.
    \State Initialize compute calendars and tool capacities.
    \For{each workflow $j$}
        \State Construct admissible option sets $\mathcal O_{ji}$.
        \State Apply empty-option, quality, and profitability screens.
        \If{$j$ passes all screens}
            \State Construct initial quality-feasible %configuration
            $\mathbf o_j^0$.
            \State Compute $\Gamma_j$ and $\widehat S_j$.
        \EndIf
    \EndFor
    \State Sort surviving workflows by
    $(-\Gamma_j,\widehat S_j,\operatorname{id}(j))$.
    \For{each workflow $j$ in sorted order}
        \If{aggregate tool capacity is insufficient}
            \State Reject $j$ and \textbf{continue}.
        \EndIf
        \State Set $\mathcal S_j^{\rm best}\gets\varnothing$,
        $b_j\gets0$; initialize queue with $\mathbf o_j^0$.
        \While{$b_j<B$ and the queue is nonempty}
            \State Extract the configuration $\mathbf o_j$
            with the smallest candidate key.
            \State Construct tentative schedule $\mathcal S_j$;
            $b_j\gets b_j+1$.
            \State Enqueue unseen quality-feasible single-task
            substitutions of $\mathbf o_j$.
            \If{$\mathcal S_j$ is complete}
                \If{$T_j^{\rm end}>D_j$ and $b_j<B$}
                    \State $(\mathcal S_j,\nu_j)\gets
                    \Call{DeadlineRepair}{\mathcal S_j,B-b_j}$.
                    \State $b_j\gets b_j+\nu_j$.
                \EndIf
                \State Recompute quality, completion time, and cost.
                \If{$\mathcal S_j$ is feasible under \textbf{(P1)}
                and $P_j-C_j>0$}
                    \If{$\mathcal S_j^{\rm best}=\varnothing$ or
                    $\mathcal S_j$ has a smaller final ranking key}
                        \State Store a copy of $\mathcal S_j$
                        in $\mathcal S_j^{\rm best}$.
                    \EndIf
                \EndIf
            \EndIf
            \State Release tentative reservations.
        \EndWhile
        \State Admit $j$ and commit $\mathcal S_j^{\rm best}$
        if nonempty; otherwise reject $j$.
    \EndFor
    \State \Return admitted workflows, configurations,
    placements, and schedules.
\end{algorithmic}
\end{algorithm}

\subsection{Randomized Multi-Policy Restart Extension (PQGS-R)}

Basic PQGS is sensitive to workflow ordering and placement
priorities because early commitments restrict subsequent
scheduling opportunities. PQGS-R mitigates this limitation
through $S\geq1$ scheduling runs with alternative workflow
orders and placement policies, each starting with empty
compute calendars and original tool capacities.

Seed 0 bypasses randomization to reproduce Basic PQGS
under identical inputs and deterministic execution.
For seeds $s=1,\ldots,S-1$, the screened workflow list
is uniformly permuted, and one of two restart-wide
placement policies is selected: completion-first,
prioritizing earlier completion over operating cost,
or cost-first, reversing these priorities.
All other algorithmic rules, search budgets, and
feasibility requirements remain unchanged.

Let $\Pi^{(s)}$ denote the independently validated
realized profit of restart $s$. PQGS-R returns the
solution achieving
\begin{equation}
    \Pi^{\rm PQGS\text{-}R}
    =
    \max_{s\in\{0,\ldots,S-1\}}
    \Pi^{(s)},
    \label{eq:pqgs_restart_profit}
\end{equation}
with exact profit ties favoring the smaller seed.
Including Basic PQGS among the restart candidates
guarantees $\Pi^{\rm PQGS\text{-}R}\geq\Pi^{\rm PQGS}$,
as established in Proposition~1, although strict
improvement remains instance-dependent.

We use $S=10$, $K_{\rm P}=2$, and $B=64$, with reported
runtimes including all ten serial runs. Detailed
placement policies and seed-0 reproduction checks
are provided in Appendix J.5.%Appendix~\ref{app:pqgs_restarts}.

\subsection{Algorithmic Properties and Computational Complexity}

\noindent\textbf{Proposition 1 (Correctness and Numerical
Tolerance Bounds).}
Under the assumptions of \textbf{(P1)}, suppose that
the admissible option sets contain all task options
available under \textbf{(P1)}, execution-cost estimates
are valid lower bounds, candidate generation and
evaluation budget $B$ are finite, and schedule commitment
enforces all constraints of \textbf{(P1)}. Then:

\begin{enumerate}
    \item \emph{Safe screening:}
    In exact arithmetic, the empty-option, quality,
    and profitability screens preserve the optimal
    objective value of \textbf{(P1)}, though not
    necessarily every optimal solution.

    \item \emph{Quality attainment:}
    In exact arithmetic, considering all strictly
    quality-improving single-task substitutions guarantees
    that every workflow passing the empty-option and
    quality screens attains its required configuration
    quality within
    $\sum_{i\in\mathcal V_j}(|\mathcal O_{ji}|-1)$
    accepted upgrades.

    \item \emph{Feasibility and termination:}
    Under the exact-arithmetic rules and the preceding
    substitution-search condition, Basic PQGS and
    PQGS-R with finitely many restarts terminate and
    return feasible solutions to \textbf{(P1)}.

    \item \emph{Restart dominance:}
    For any $S\geq1$, if seed 0 reproduces Basic PQGS
    and PQGS-R retains the highest-profit feasible
    restart solution, then
    $\Pi^{\rm PQGS\text{-}R}\geq\Pi^{\rm PQGS}$.

    \item \emph{Numerical tolerance bounds:}
    Suppose $\epsilon\geq0$ affects only the prescribed
    comparison rules, with underlying cost and quality
    quantities evaluated exactly.
    Let $\mathcal J_\epsilon$ denote the workflows
    removed by $P_j\leq\underline C_j+\epsilon$ and
    $\Pi^\star_{\rm scr}$ the optimal profit after
    excluding these workflows, with all other
    constraints unchanged. Then
    \begin{equation}
        0\leq\Pi^\star-\Pi^\star_{\rm scr}
        \leq|\mathcal J_\epsilon|\epsilon.
        \label{eq:pqgs_profit_tolerance_bound}
    \end{equation}
    For a workflow with nonempty admissible option sets,
    if no single-task substitution satisfying
    $\Delta Q_{ji}>\epsilon$ remains, then
    \begin{equation}
        0\leq Q_j^{\max}-Q_j(\mathbf o_j)
        \leq|\mathcal V_j|\epsilon.
        \label{eq:pqgs_quality_tolerance_bound}
    \end{equation}
    If the workflow also passes the tolerance-based
    quality screen, then
    \begin{equation}
        \big[Q_j^{\min}-Q_j(\mathbf o_j)\big]_+
        \leq(|\mathcal V_j|+1)\epsilon,
        \label{eq:pqgs_quality_deficit_bound}
    \end{equation}
    where $[x]_+=\max\{x,0\}$.
\end{enumerate}

\noindent\emph{Proof:}
See Appendix B. %Appendix~\ref{app:pqgs_properties}.

The tolerance bounds isolate the effects of prescribed
comparison rules rather than general floating-point
errors. They neither establish a scheduler approximation
guarantee nor relax the final admission constraints.
All reported experimental solutions are independently
validated against \textbf{(P1)}.

\noindent\textbf{Computational complexity.}
Let $V=\sum_{j\in\mathcal J}|\mathcal V_j|$,
$E=\sum_{j\in\mathcal J}|\mathcal E_j|$,
$N=|\mathcal N|$, and $O$ denote the maximum number
of candidate options per task before admissibility
filtering. Under direct time-slot scanning, precomputed
option attributes, and constant-time substitution-score
evaluation, the principal computational operations of
Basic PQGS are bounded by $   \mathcal O\Big(VON+O^2\sum_{j\in\mathcal J}|\mathcal V_j|^2 + BV(1+K_{\rm P})NT^2 + BNE +|\mathcal J|\log|\mathcal J|
    \Big).$
% \begin{equation}
% \begin{aligned}
%     \mathcal O\bigg(
%     &VON+O^2\sum_{j\in\mathcal J}|\mathcal V_j|^2\\
%     &+BV(1+K_{\rm P})NT^2+BNE\\
%     &+|\mathcal J|\log|\mathcal J|
%     \bigg).
% \end{aligned}
% \label{eq:pqgs_complexity}
% \end{equation}
The terms account for option construction and screening,
quality upgrades, placement scanning, precedence
processing, and workflow sorting, respectively.

This bound characterizes the principal operations rather
than end-to-end complexity, excluding additional
candidate-management, ranking, repair-path, tool-capacity,
and resource-calendar overhead. In particular, $B$
bounds configuration evaluations and repair trials
rather than individual internal operations. Appendix C
%Appendix~\ref{app:pqgs_complexity} 
provides the detailed
derivation and scope of the bound.

For PQGS-R with $S$ serial runs, the bound on these
principal operations scales by a factor of $S$,
excluding restart initialization and final selection.

\section{Numerical Evaluation}
\label{sec:evaluation}

We evaluate solution quality against a certified MILP
optimum using a three-workflow instance, investigate the
economic value of optional verification and joint
optimization through five-workflow sensitivity studies,
and assess scalability with up to 50 workflows.
All methods use identical inputs within each experiment,
and all reported solutions are independently validated
against \textbf{(P1)}.

% \section{Numerical Evaluation}
% \label{sec:evaluation}

% We evaluate the economic benefits of joint agent selection, verification, and scheduling, as well as the solution quality and scalability of the proposed heuristics. A three-workflow instance compares Basic PQGS and PQGS-R against the certified MILP optimum. A five-workflow instance investigates the value of optional verification and joint optimization under varying quality requirements, deadlines, verification costs, and resource capacities. Larger workloads of up to 50 workflows evaluate computational scalability. Within each experiment, all methods use identical input parameters, and every reported solution is independently validated against the complete constraints of \textbf{(P1)}.

\subsection{Experimental Setup}
\label{subsec:small_setup}

\noindent\textbf{Workload construction.}
Workloads are derived from the Harvard MadSys
FreeInference Agentic Trace\footnote{\url{https://github.com/HarvardMadSys/freeinference_agentic_trace}},
commit \mbox{\texttt{2b795dbf5eac}}.
The 3--20-workflow instances use the July 5--11, 2026
partition, while the 30- and 50-workflow instances
additionally use the subsequent three weekly partitions.
We construct nested workloads through deterministic
selection of distinct root sessions and their complete
descendant trees, without cloning workflows or requests.
Each $(\texttt{session\_id},\texttt{step})$ pair defines
a task, with sequence and branch-and-join edges derived
from consecutive requests and subagent spawn/return events.
The three-workflow benchmark contains 36 tasks and
36 precedence edges. Detailed selection and batching
procedures are provided in Appendix I.1.
% Appendix~\ref{app:trace_selection}.
%
For task $(j,i)$, the physical-duration proxy is
$ \tau_{ji}
    =
    \max\{1,t_{ji}^{\rm end}-t_{ji}^{\rm start}\}
    +
    \max\big(\{0\}\cup\{\ell_c:c\in\mathcal C_{ji}\}\big),$
where $\mathcal C_{ji}$ denotes recorded tool calls,
and timestamps and tool-call latencies are in milliseconds.
Output size is estimated using 32 bits per token:
$   s_{ji}
    =
    32\left(
        \text{completion tokens}_{ji}
        +
        \sum_{c\in\mathcal C_{ji}}
        \text{result tokens}_c
    \right).$

\noindent\textbf{Agent and infrastructure profiles.}
Table~\ref{tab:agent_profiles} specifies three primary
agents and three heterogeneous computing nodes.
The primary processing duration in slots is
$ p_{jia}^{n}
    =
    \max\left\{
        1,
        \left\lceil
        \frac{\tau_{ji}\mu_a\nu_n}{1000\Delta}
        \right\rceil
    \right\},$
where $\mu_a$ and $\nu_n$ are the agent and node
processing-time multipliers, respectively.

\begin{table}[!t]
    \centering
    \caption{Primary-Agent and Computing-Node Profiles}
    \label{tab:agent_profiles}
    \footnotesize
    \setlength{\tabcolsep}{4pt}
    \begin{tabular}{lcccc}
        \hline
        \textbf{Agent} &
        \textbf{Time mult.} &
        \textbf{Demand} &
        \textbf{Cost (\$)} &
        \textbf{Quality}\\
        \hline
        Economy  & 1.20 & 0.50 & 0.01 & 0.79\\
        Standard & 1.00 & 1.00 & 0.03 & 0.87\\
        Premium  & 0.80 & 1.50 & 0.08 & 0.94\\
        \hline
    \end{tabular}

    \vspace{0.08cm}

    \begin{tabular}{lccc}
        \hline
        \textbf{Node} &
        \textbf{Capacity} &
        \textbf{Time mult.} &
        \textbf{Price (\$)}\\
        \hline
        EDGE        & 1.00 & 1.35 & 0.017\\
        BALANCED    & 1.50 & 1.00 & 0.020\\
        ACCELERATED & 2.00 & 0.75 & 0.030\\
        \hline
    \end{tabular}

    \vspace{0.05cm}
    \raggedright
    Agent costs are per execution; node prices are per
    capacity-second. Compute demands and capacities use
    the same normalized units.
\end{table}

For the small instance, the optional verifier CHECKER
has compute demand 0.75, a model charge of \$0.04 per
execution, and processing duration equal to 0.35 of
nominal Standard processing. Its post-verification
qualities for Economy, Standard, and Premium are
0.85, 0.92, and 0.97, respectively.
Inter-node latency and bandwidth are 0.025~s and
100~Mbps for EDGE--BALANCED and BALANCED--ACCELERATED,
and 5~s and 10~Mbps for EDGE--ACCELERATED.
Same-node communication delay is zero.
Workflow structures, timestamps, token counts, tool categories,
and tool-call latencies are trace-derived. Agent capabilities,
verification profiles, infrastructure and network parameters,
resource prices, service requirements, and revenues are
controlled synthetic inputs rather than empirically calibrated
measurements. These profiles are not intended to estimate
the profitability of a particular deployed LLM service;
rather, they provide reproducible capability--cost tradeoffs
for evaluating the structural and algorithmic consequences
of optional verification.

\noindent\textbf{Service and resource parameters.}
The small instance uses $T=30$, $\Delta=10$~s,
$Q_j^{\min}=0.88$, and equal task-quality weights
$\omega_{ji}=1/|\mathcal V_j|$.
Arrival slots are
$A_j=\lceil(t_j^0-t^0)/(1000\Delta)\rceil$,
where $t_j^0$ is workflow $j$'s earliest request
timestamp and $t^0=\min_j t_j^0$.

Deadlines and revenues are constructed independently
of optimization outcomes using Premium on ACCELERATED
as the canonical execution profile. Let $p_{ji}^{\rm can}$
denote its processing duration and
$L_j=\sum_{i\in\mathcal V_j}p_{ji}^{\rm can}$
its serialized workflow duration, excluding verification,
communication, task overlap, and resource waiting.
Small-instance deadlines and revenues are $  D_j=A_j+\lceil1.5L_j\rceil$ and $P_j=\operatorname{round}_{12}(1.25C_j^{\rm can}),$
where $C_j^{\rm can}$ includes canonical primary-model,
compute, and tool costs, and $\operatorname{round}_{12}$
denotes rounding to 12 decimal places.
Revenues remain fixed across alternative configurations
and schedules.

Six shared tool categories have aggregate quotas and
per-call charges, with $m_{jir}=h_{jir}$ under the
adopted one-unit-per-call policy in all evaluated
instances. Detailed parameter definitions are provided
in Appendix D.1.%Appendix~\ref{app:experimental_parameters}.

\noindent\textbf{Implementation and validation.}
The MILP is implemented in Python using Gurobi 11.0.0.
Small-instance and scalability runs use one thread,
seed zero, a 180-s time limit, and relative and
absolute MIP-gap tolerances of $10^{-8}$.
Other experiments use their recorded solver settings.
Certified MILP optima are used only for ex-post
heuristic evaluation.

An independent validator reconstructs the constraints
of \textbf{(P1)} from immutable JSON inputs and
serialized decisions. All reported solutions pass
validation. Complete inputs, provenance metadata,
configuration hashes, and generation records are
provided in the accompanying machine-readable artifacts.

\subsection{Solution Quality and Computational Performance}
\label{subsec:small_comparison}

For instances with certified positive optimal profit
$\Pi^\star$, define the relative profit shortfall of
method $m$ as
\begin{equation}
    g_m
    =
    \frac{\Pi^\star-\Pi^m}{\Pi^\star}\times100\%,
    \label{eq:pqgs_gap}
\end{equation}
where $\Pi^m$ is its validated realized profit.

\begin{table}[!t]
    \centering
    \caption{Solution Quality and Runtime on the Small Instance}
    \label{tab:small_comparison}
    \footnotesize
    \setlength{\tabcolsep}{4pt}
    \begin{tabular}{lrrr}
        \hline
        \textbf{Metric} &
        \textbf{MILP} &
        \textbf{PQGS} &
        \textbf{PQGS-R}\\
        \hline
        Revenue (\$)              & 17.980 & 17.980 & 17.980\\
        Primary-model cost (\$)   & 1.060  & 1.030  & 1.080\\
        Primary-compute cost (\$) & 5.460  & 6.520  & 5.630\\
        Tool cost (\$)            & 0.154  & 0.154  & 0.154\\
        Total cost (\$)           & 6.674  & 7.704  & 6.864\\
        Profit (\$)               & \textbf{11.306} & 10.276 & 11.116\\
        Profit shortfall (\%)     & 0.00   & 9.11   & 1.68\\
        Runtime (s)               & 2.670  & \textbf{0.0871} & 0.3648\\
        Admitted workflows        & 2      & 2      & 2\\
        Verification stages       & 0      & 0      & 0\\
        \hline
    \end{tabular}
\end{table}

Table~\ref{tab:small_comparison} compares Basic PQGS
and PQGS-R with the certified MILP optimum of \$11.306.
All methods admit W1 and W2 and use no verification,
yielding identical revenues and tool costs. Basic PQGS
has a 9.11\% profit shortfall, which PQGS-R reduces to
1.68\%, recovering \$0.840 (81.55\%) of the loss relative
to the optimum. The improvement primarily reflects more
economical capability and placement decisions, which
reduce primary-compute cost without changing admission.
Both heuristics return independently validated feasible
solutions substantially faster than the MILP. Basic PQGS
requires 0.0871~s, while all ten serial PQGS-R runs require
0.3648~s, compared with 2.670~s for Gurobi. Thus, Basic
PQGS provides the lowest computational overhead, while
PQGS-R trades additional search for substantially improved
solution quality.
Detailed solver statistics, restart outcomes, QoS
measurements, validation results, schedules, and resource
utilization are provided in Appendix D.
% Appendix~\ref{app:small_results}.
We next use the tractable five-workflow instance to
isolate the economic effects of optional verification
and joint capability allocation and scheduling through
exact MILP comparisons.

\subsection{Medium-Instance Results}
\label{subsec:medium_results}

The medium instance extends the small benchmark to five
workflows comprising 62 tasks and 61 precedence edges.
We set the minimum workflow quality to 0.92, CHECKER
compute demand to 0.50, its model charge to \$0.02 per
execution, and the deadline multiplier to 2.00, yielding
$T=292$ with $\Delta=10$~s. All other parameters follow
Section~\ref{subsec:small_setup} and are specified
independently of solver outcomes.

Gurobi certifies an optimal profit of \$9.035 with zero
MIP gap. The independently validated solution admits W3
and W5 and selects four CHECKER stages among 19 executed
tasks. Selective verification and stronger Premium
execution coexist in the optimal solution, illustrating
that the two capabilities can be combined selectively
across tasks rather than imposed as uniform policies.

As a diagnostic control, increasing only the quality
requirement from 0.88 to 0.92 under the original
small-instance CHECKER and deadline parameters yields
\$8.786 profit and no verification. Thus, stricter quality
requirements alone need not induce verification; its
economic value also depends on execution costs, resource
demands, and scheduling flexibility.
The nominal medium instance is solved exactly, so the
following baseline and sensitivity studies use MILP
solutions to isolate capability-allocation and coordination
effects from heuristic solution errors. Detailed workload
construction, parameters, solver statistics, QoS outcomes,
validation results, schedules, and resource utilization are
provided in Appendix E.%Appendix~\ref{app:medium_results}.

\subsection{Value of Optional Verification and Joint Optimization}
\label{subsec:baseline_comparison}

We compare Joint P1 with four restricted policies.
\emph{No-Verify} prohibits verification,
\emph{Verify-All} requires it for every eligible task,
and \emph{Premium-All} uses the highest-quality primary
configuration without verification. \emph{Decoupled}
first selects a quality-feasible capability configuration
for each workflow by minimizing a placement-independent
cost lower bound, then solves \textbf{(P1)} exactly with
the selected primary and verifier identities fixed.
Thus, its second stage still optimizes admission, placement,
and scheduling but cannot revise capability choices.
Exact policy definitions and the Decoupled Stage-1
formulation are provided in Appendix F.1.
% Appendix~\ref{app:baseline_policies}.
The closest existing agentic serving methods optimize
different objectives or decision spaces and therefore do
not directly address the provider-profit problem considered
here; these restricted policies instead provide controlled
comparisons that isolate the economic effects of optional
verification and capability--scheduling coupling under
identical service contracts and resources.
Since each restricted policy defines a subset of the
feasible solutions of \textbf{(P1)}, Joint P1 weakly
dominates them in optimal profit. All final solutions are
independently validated.

\begin{figure}[!t]
    \centering
    \subfloat[\footnotesize Provider profit]{
        \includegraphics[width=0.47\columnwidth]{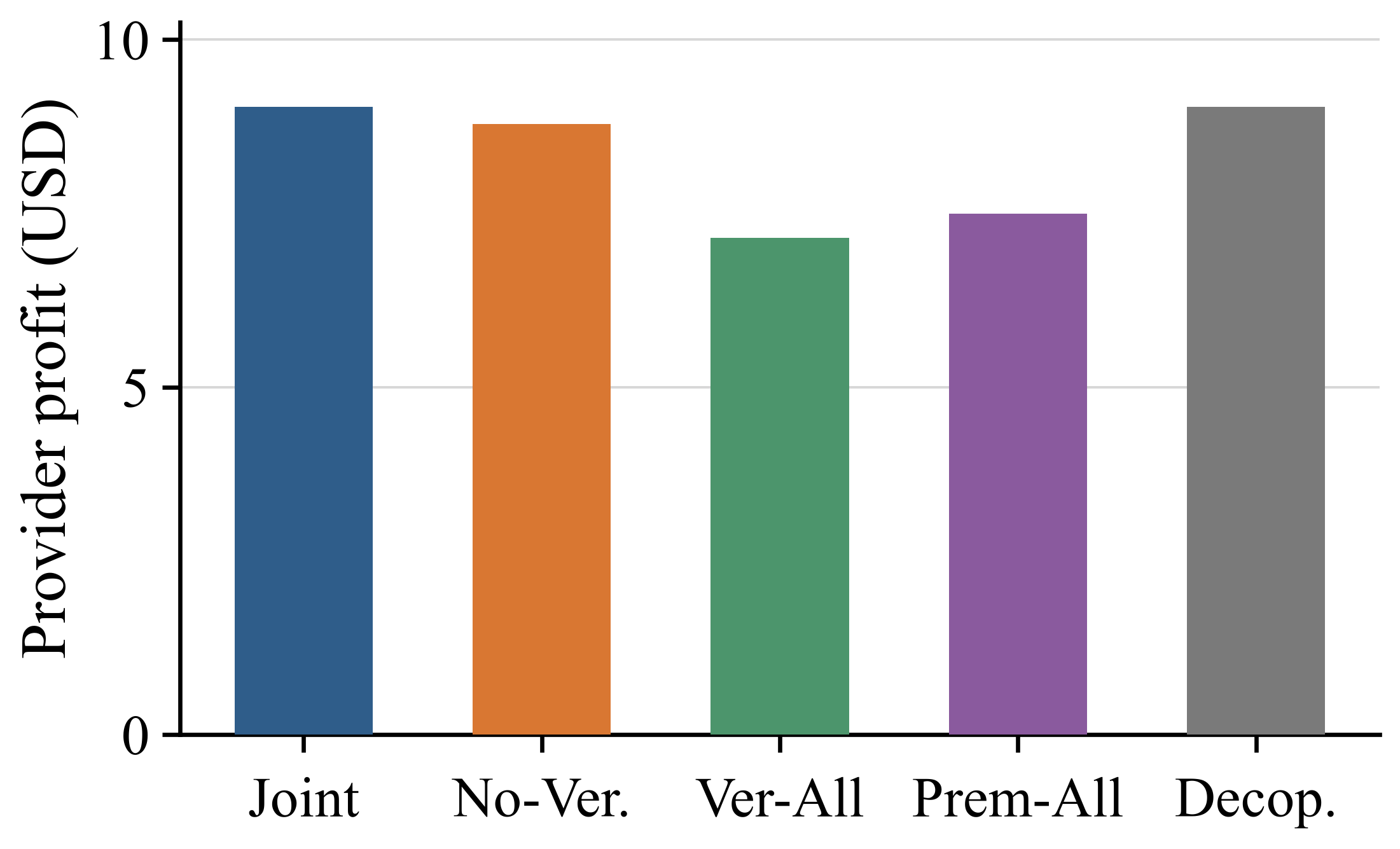}
        \label{fig:baseline_comparison1}
    }
    \hfill
    \subfloat[\footnotesize Admission and verification]{
        \includegraphics[width=0.47\columnwidth]{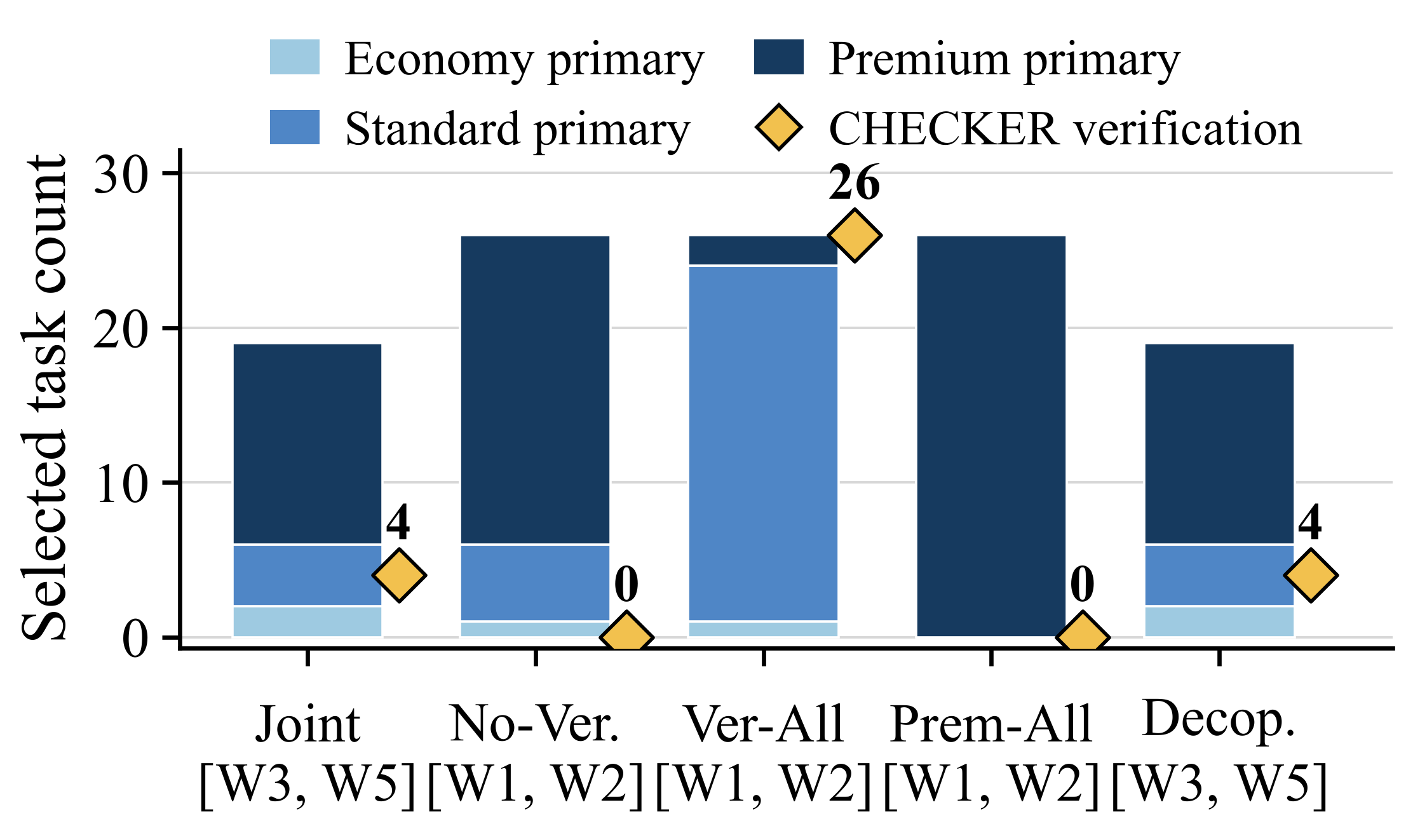}
        \label{fig:baseline_comparison2}
    }
    \caption{Economic and allocation outcomes under joint
    optimization and restricted capability-allocation policies.}
    \label{fig:baseline_comparison}
\end{figure}

\noindent\textbf{Economic value of optional verification.}
As shown in Fig.~\ref{fig:baseline_comparison1}, Joint P1
achieves \$9.035 profit, improving upon No-Verify,
Verify-All, and Premium-All by 2.83\%, 26.43\%, and
20.53\%, respectively; Decoupled matches Joint P1 at
the nominal operating point.

Figure~\ref{fig:baseline_comparison2} shows that Joint P1
admits W3 and W5 and selects four CHECKER stages, whereas
the three uniform capability policies admit W1 and W2.
Joint P1 executes fewer primary tasks than No-Verify
(19 versus 26) yet achieves higher revenue and profit.
Relative to No-Verify, this change in admission increases
revenue by \$0.345 while increasing operating cost by only
\$0.096. Thus, selective verification can alter the
profitable admission set rather than merely reduce
individual-task costs. Detailed allocations and cost
decompositions are provided in Appendix F.
% Appendix~\ref{app:baseline_details}.

\begin{figure}[!t]
    \centering
    \includegraphics[width=0.45\columnwidth]{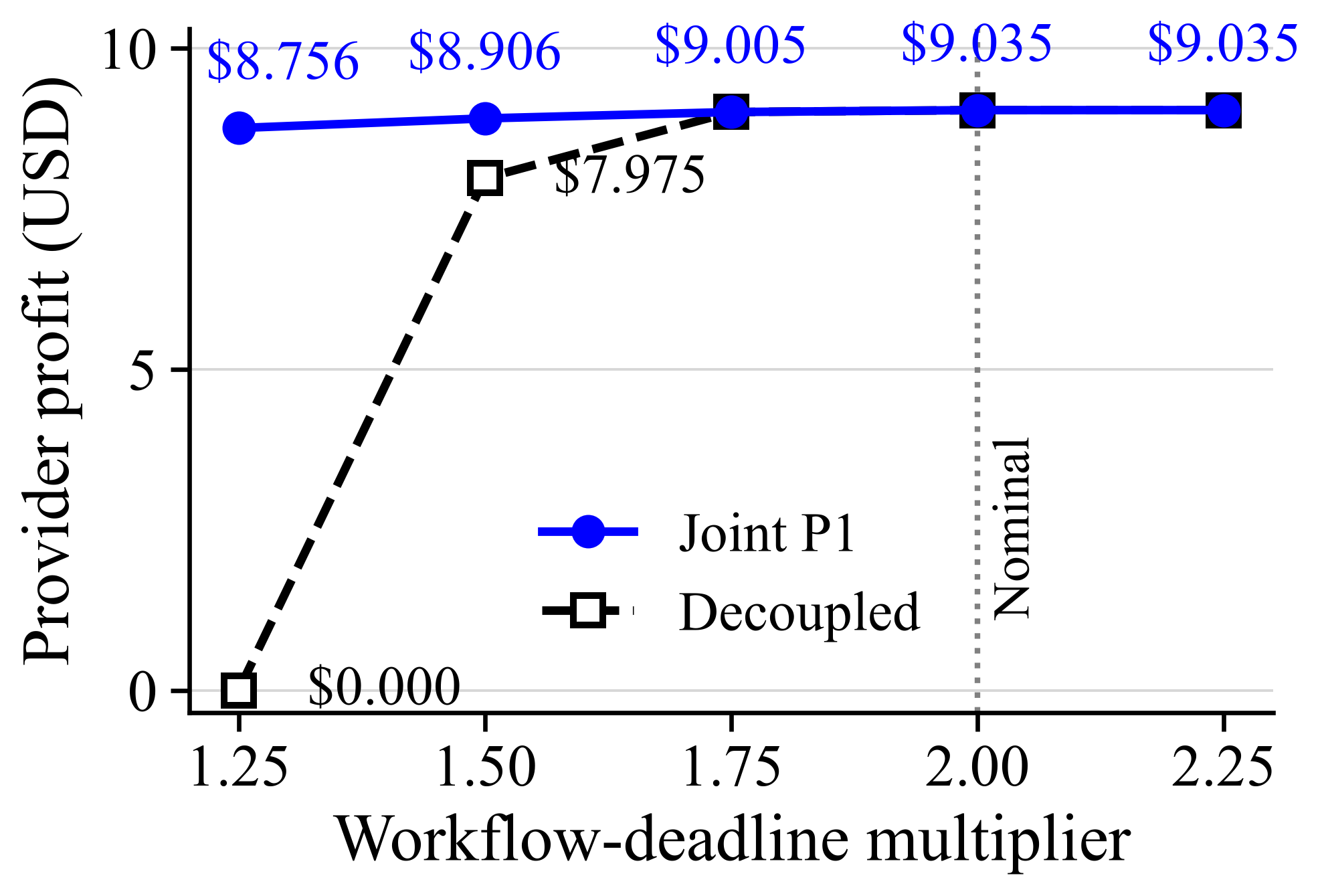}
    \caption{Provider profit of Joint P1 and Decoupled
    under varying workflow-deadline multipliers.}
    \label{fig:joint_decoupled_deadline}
\end{figure}

\noindent\textbf{Value of joint capability allocation and scheduling.}
Figure~\ref{fig:joint_decoupled_deadline} shows that Joint P1
and Decoupled achieve identical optimal profits at deadline
multipliers of 1.75 and above, where independently selected
capabilities remain compatible with globally optimal schedules.
Under tighter deadlines, however, coordination becomes
valuable. At 1.50, Joint P1 earns \$8.906 versus \$7.975
for Decoupled, an 11.67\% coordination benefit. At 1.25,
Joint P1 remains profitable at \$8.756, whereas Decoupled
admits no workflow.

The loss arises because Decoupled cannot revise its
Stage-1 capability choices in response to scheduling
constraints, despite solving the subsequent scheduling
problem exactly. Joint P1 instead adapts capability
selection, verification, placement, and scheduling jointly,
preserving profitable admission opportunities under tight
deadlines. This behavior is consistent with Theorem~4:
decoupling can be optimal when independently selected
configurations remain compatible with globally optimal
schedules but can otherwise eliminate profitable service
opportunities. The \$8.756-versus-zero result at 1.25
provides a concrete numerical example of the failure mode
characterized by Theorem~4. Detailed deadline-sensitivity
results are provided in Appendix F.4.

\subsection{Verification-Cost, Quality, and Network Sensitivity}
\label{subsec:verification_sensitivity}

\noindent\textbf{Verification-cost sensitivity.}
We scale the CHECKER model charge by
$\alpha_{\mathrm V}\in\{0,0.25,0.5,1,1.5,2,3,4\}$,
with all other nominal medium-instance parameters fixed.

\begin{figure}[!t]
    \centering
    \subfloat[\footnotesize Provider profit]{
        \includegraphics[width=0.47\columnwidth]{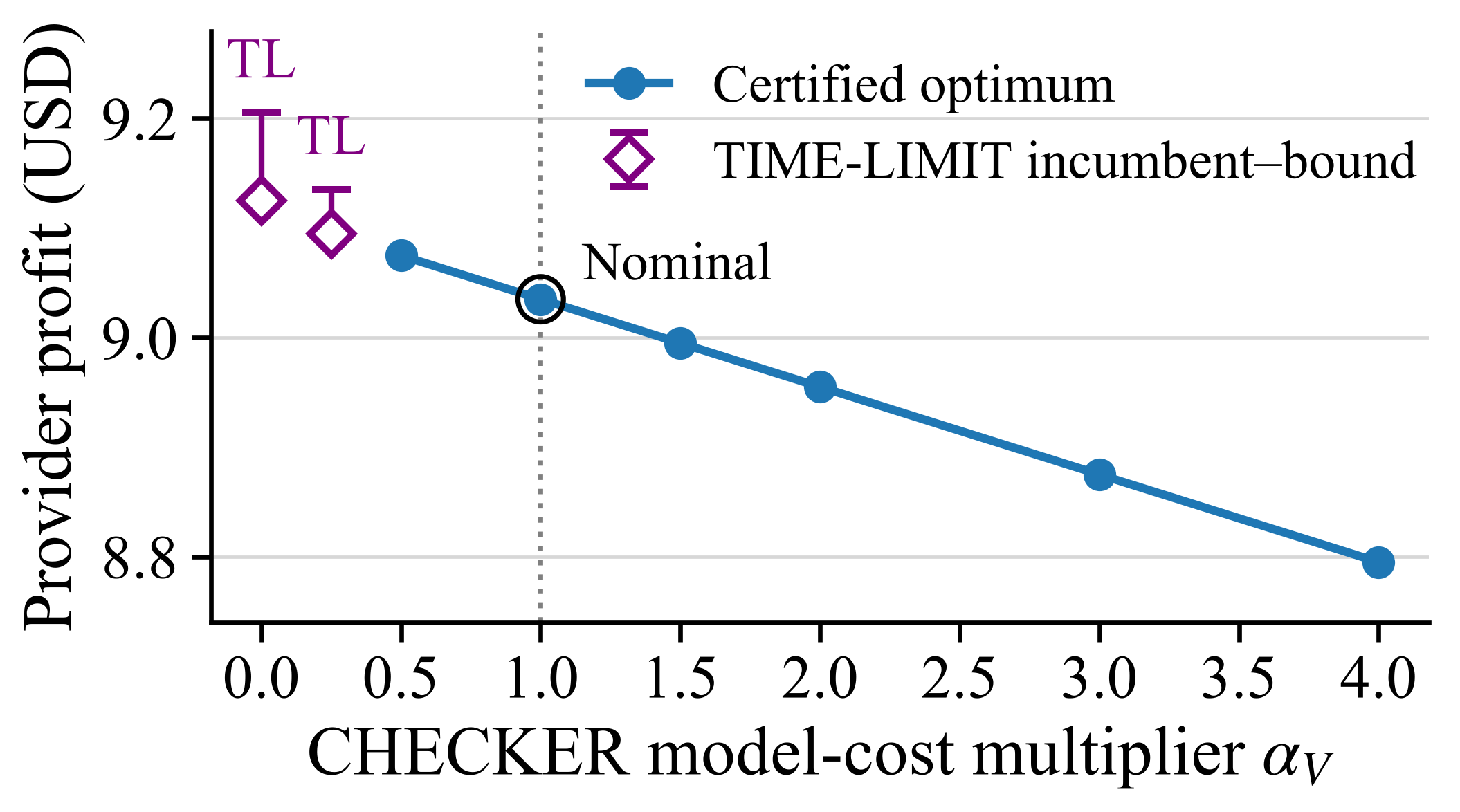}
        \label{fig:checker_cost_profit}
    }
    \hfill
    \subfloat[\footnotesize Primary-agent and CHECKER selections]{
        \includegraphics[width=0.47\columnwidth]{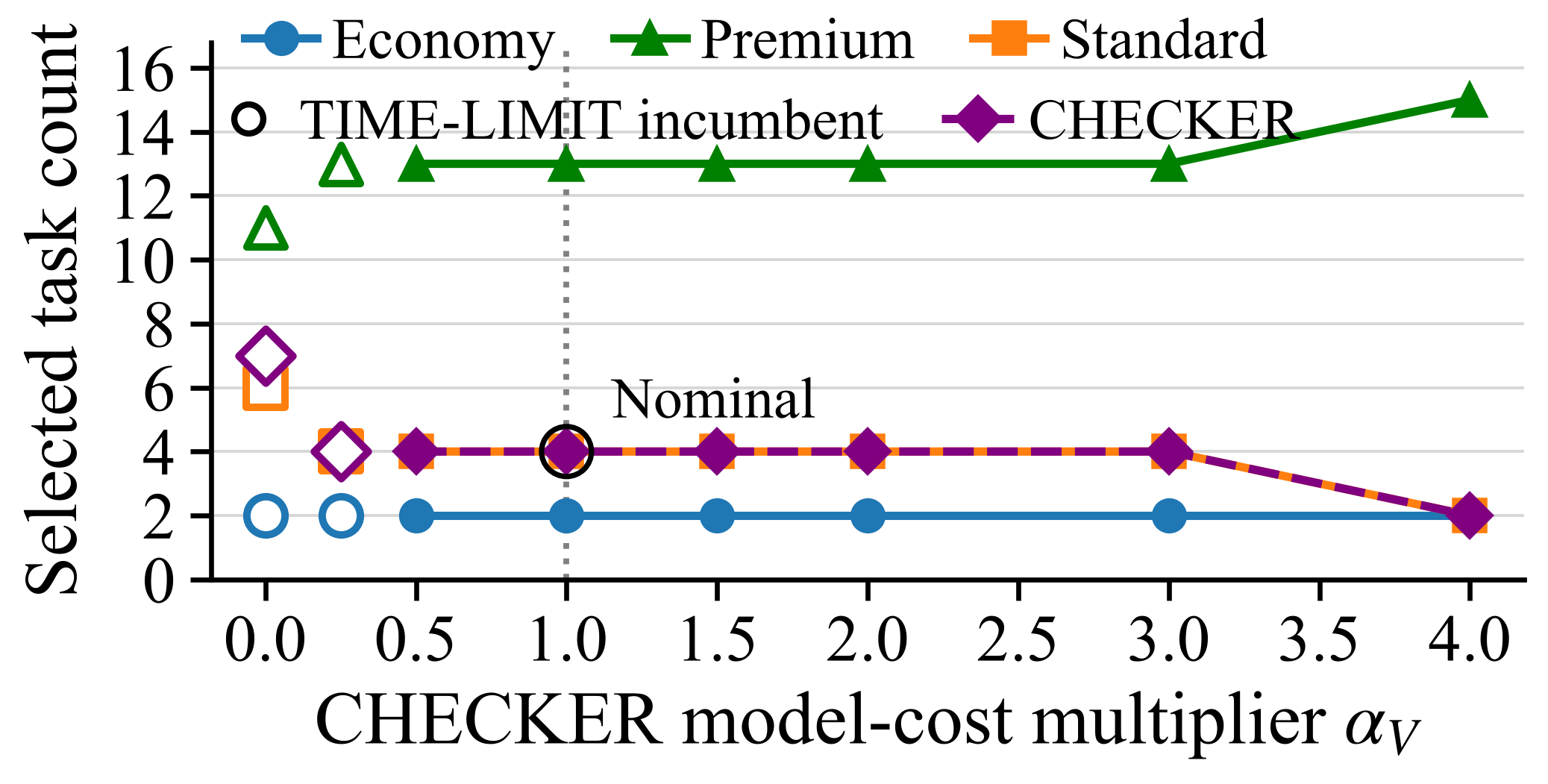}
        \label{fig:checker_cost_selections}
    }
    \caption{Provider profit and capability allocation versus
    the CHECKER model-charge multiplier $\alpha_{\mathrm V}$.
    Results at $\alpha_{\mathrm V}=0$ and $0.25$ are validated
    time-limit incumbents.}
    \label{fig:checker_cost_sensitivity}
\end{figure}

All reported solutions admit W3 and W5. At the certified
points $0.5\leq\alpha_{\mathrm V}\leq3$, the reported
solutions use four CHECKER stages. Since the certified
optima at $\alpha_{\mathrm V}=0.5$ and $3$ have equal
nominal verification expenditure, Theorem~2 and the
uniform positive CHECKER charge further guarantee that
every optimum for $\alpha_{\mathrm V}\in(0.5,3)$ contains
exactly four verification stages and that optimal profit is
affine on $[0.5,3]$ with slope $-0.08$.

From $\alpha_{\mathrm V}=1$ to $4$, optimal profit decreases
from \$9.035 to \$8.795 (2.66\%). At $\alpha_{\mathrm V}=4$,
verification decreases from four to two stages as stronger
Premium execution substitutes for verified lower-cost
execution. Thus, increasing verification charges induces
the predicted shift toward lower verification expenditure.
The time-limit incumbents at $\alpha_{\mathrm V}=0$ and
$0.25$ are excluded from these optimality-based conclusions.
Detailed results are provided in Appendix G.1.
% Appendix~\ref{app:checker_cost_sensitivity}.

\begin{figure}[!t]
    \centering
    \subfloat[\footnotesize Provider profit]{
        \includegraphics[width=0.47\columnwidth]{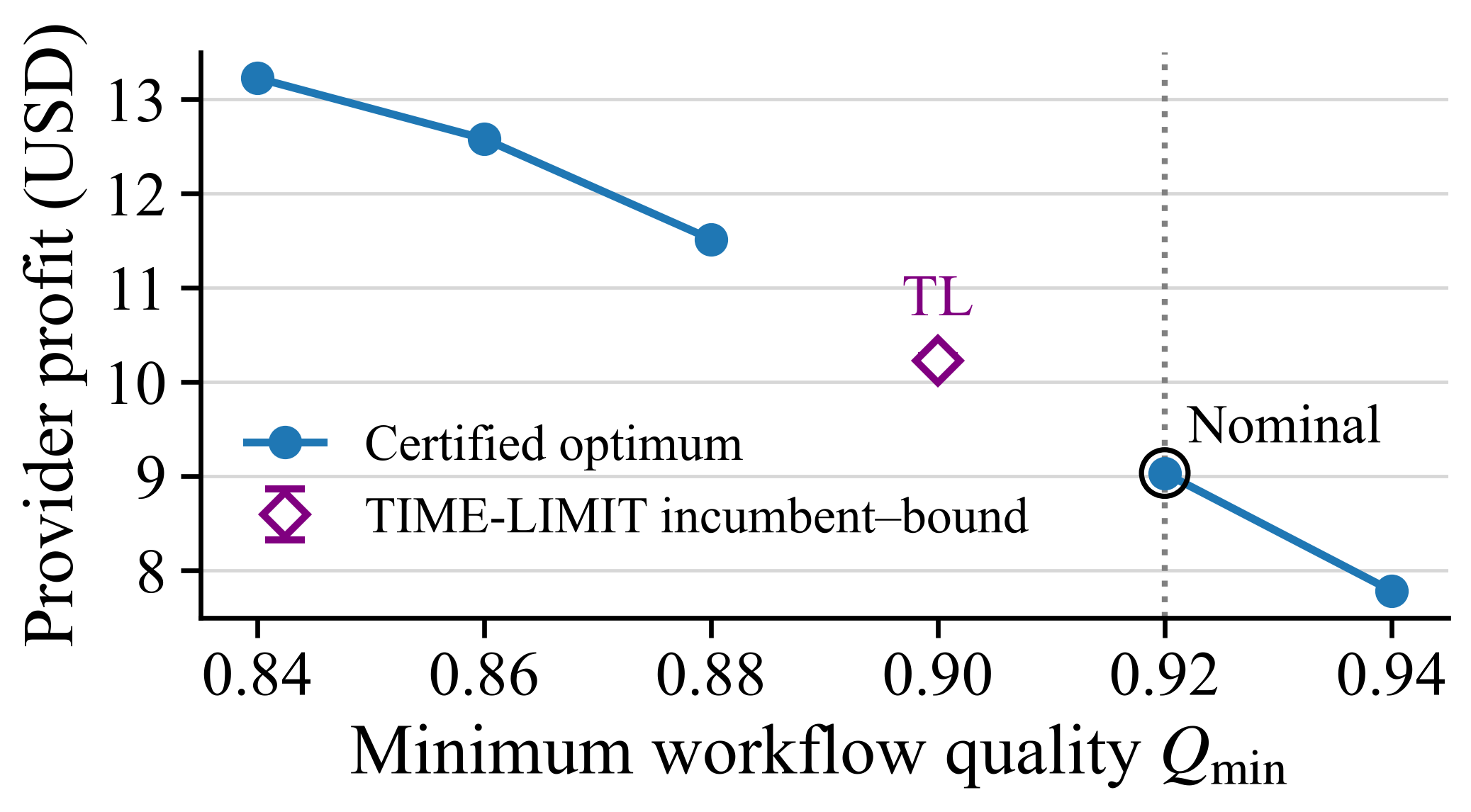}
        \label{fig:quality_profit}
    }
    \hfill
    \subfloat[\footnotesize Primary-agent allocation and CHECKER usage]{
        \includegraphics[width=0.47\columnwidth]{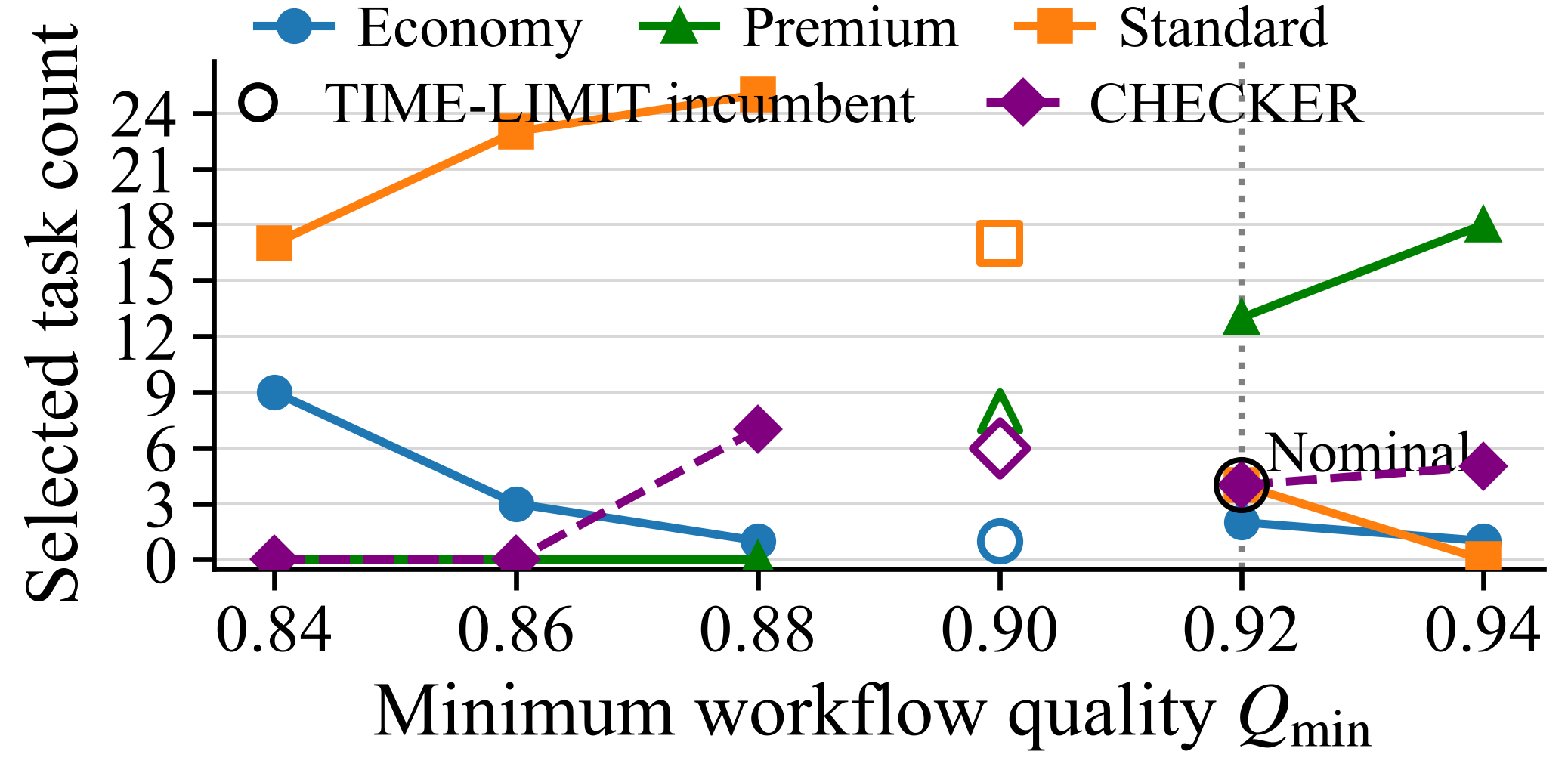}
        \label{fig:quality_selections}
    }
    \caption{Provider profit and capability allocation versus
    $Q^{\min}$. The result at $Q^{\min}=0.90$ is a validated
    time-limit incumbent; all others are certified optimal.}
    \label{fig:quality_sensitivity}
\end{figure}
\noindent\textbf{Workflow-quality sensitivity.}
We vary the common minimum workflow quality over
$Q^{\min}\in\{0.84,0.86,0.88,0.90,0.92,0.94\}$,
with all other inputs fixed.
Increasing $Q^{\min}$ from 0.84 to 0.94 reduces optimal
profit from \$13.226 to \$7.785 (41.14\%). More importantly,
verification usage is nonmonotonic: across the certified
points $Q^{\min}=0.84,0.86,0.88,0.92,0.94$, the CHECKER
counts are $0,0,7,4,5$, respectively. W1 and W2 remain
admitted through $Q^{\min}=0.88$, whereas the admitted set
changes to W3 and W5 at $Q^{\min}=0.92$. This behavior
does not rely on the time-limit incumbent at
$Q^{\min}=0.90$ and is consistent with Theorem~3.
The transition from $Q^{\min}=0.92$ to $0.94$ isolates
the capability-substitution effect without an admission
change. W3 and W5 remain admitted, yet four tasks switch
from verified execution to stronger primary-only execution,
while five others adopt verification. Thus, nine task-level
verification decisions change even though the aggregate
CHECKER count increases only from four to five. Aggregate
verification counts can therefore conceal substantial and
opposing capability substitutions. Unlike verification
charges, tighter quality requirements need not induce a
monotonic verification response.

\noindent\textbf{Network sensitivity.}
We also scale inter-node latency and effective bandwidth
over the ranges detailed in Appendix G.
% Appendix~\ref{app:verification_sensitivity}.
Across these sweeps, Joint P1, No-Verify, and Decoupled
retain their nominal profits, admission decisions, and
aggregate capability allocations. This invariance is
instance-dependent and does not imply that communication
delays are generally irrelevant to verification-aware
scheduling.

\subsection{Joint Scheduling Under Resource Contention}
\label{subsec:capacity_sensitivity}

% We examine whether joint capability allocation and scheduling become more valuable under compute scarcity by scaling every node's capacity as
We examine how compute scarcity affects the value of joint capability allocation and scheduling by uniformly scaling node capacities as
\begin{equation}
    R_n\leftarrow\beta_{\rm R}R_n,\quad
    \beta_{\rm R}\in\{0.75,1,1.25,1.5,2\},
    \label{eq:eval_capacity_scale}
\end{equation}
with all other nominal medium-instance parameters fixed.

\begin{figure}[!t]
    \centering
    \subfloat[\footnotesize Provider profit]{
        \includegraphics[width=0.47\columnwidth]{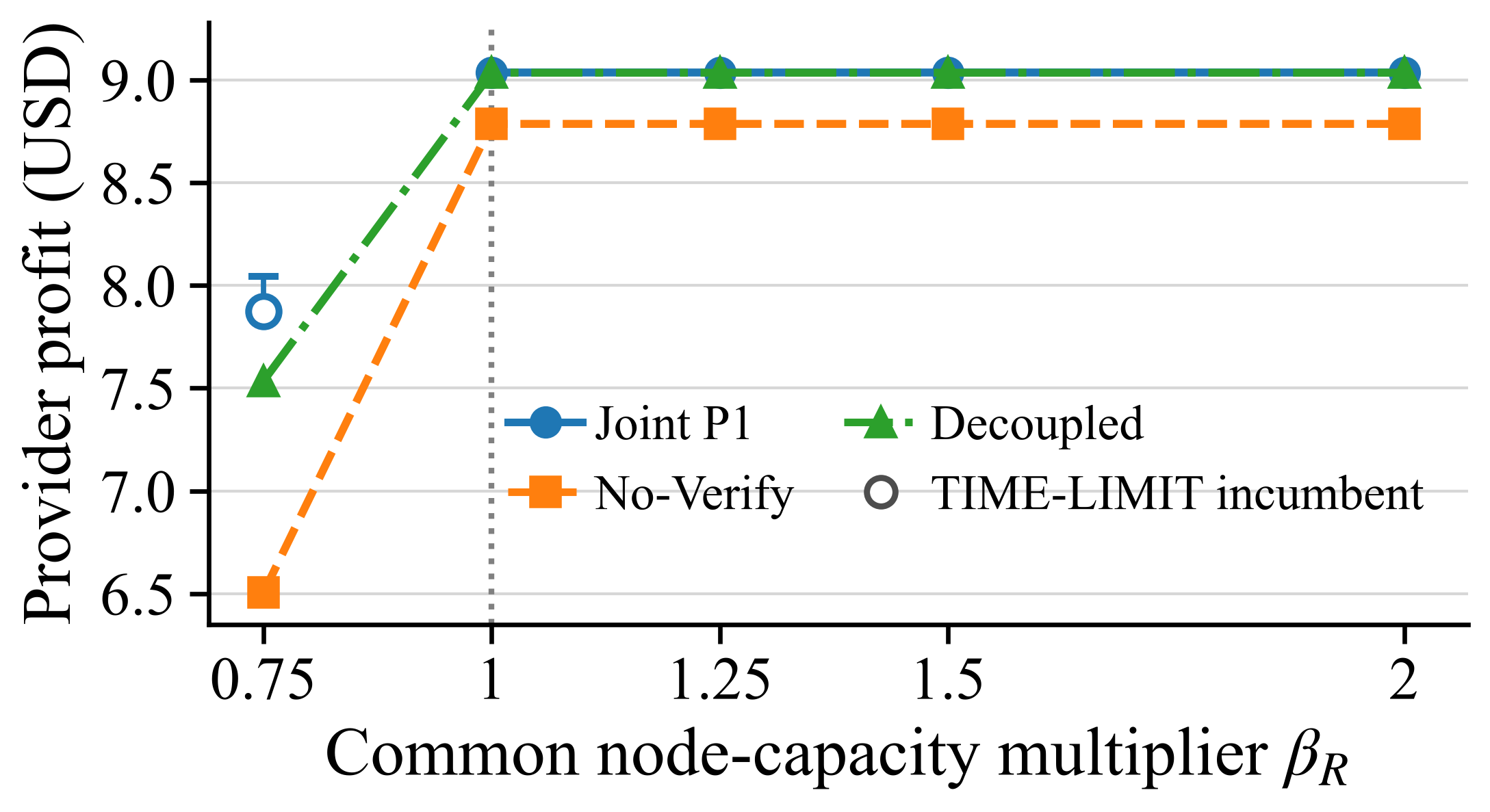}
        \label{fig:resource_profit}
    }
    \hfill
    \subfloat[\footnotesize Workflow admission]{
        \includegraphics[width=0.47\columnwidth]{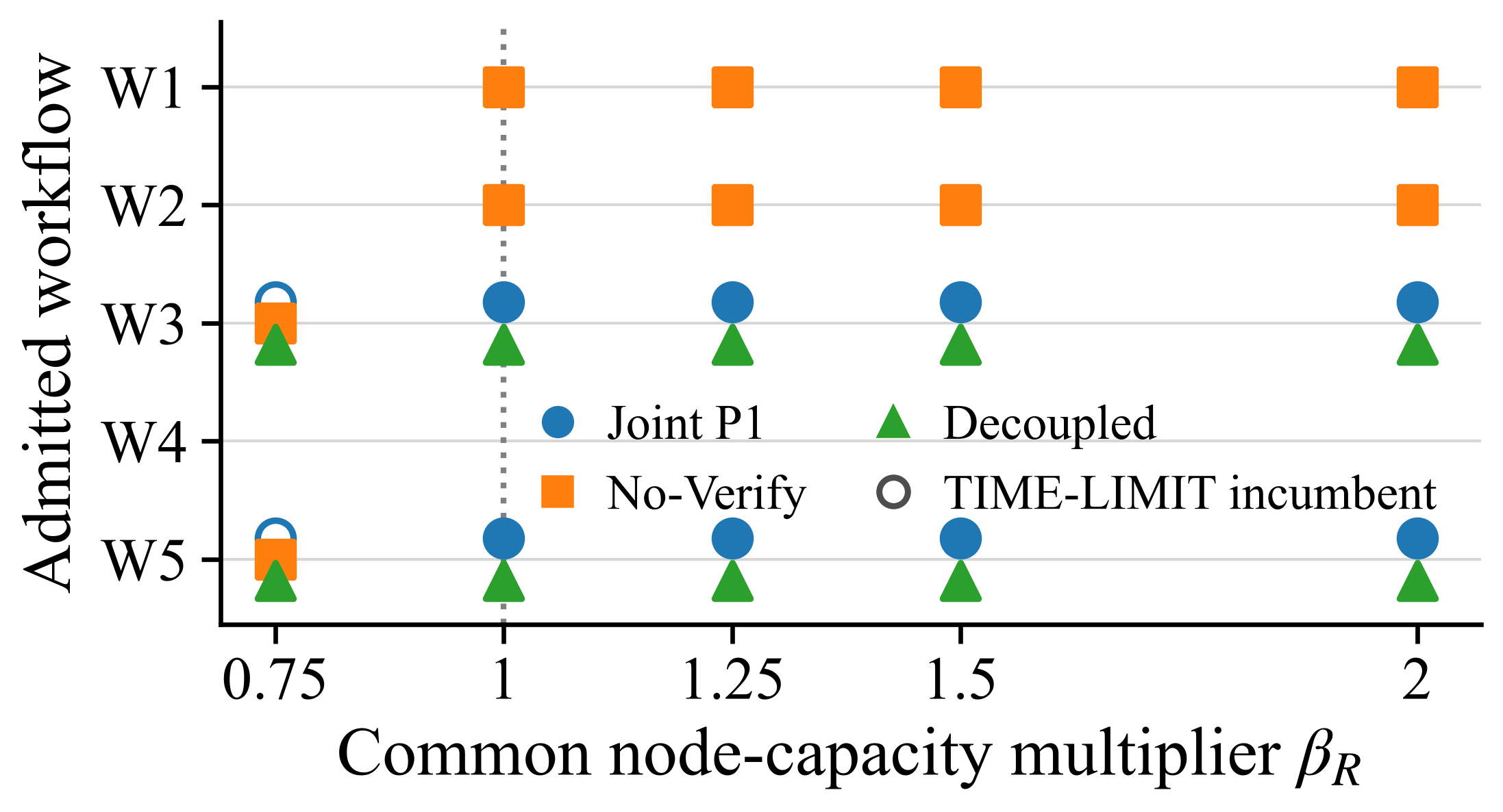}
        \label{fig:resource_admission}
    }
    \caption{Provider profit and workflow admission under
    node-capacity scaling. At $\beta_{\rm R}=0.75$, the
    Joint-P1 result is a validated time-limit incumbent with
    upper bound \$8.0452; all others are certified optimal.}
    \label{fig:resource_contention}
\end{figure}

At $\beta_{\rm R}=0.75$, Joint P1 obtains a validated
profit of \$7.875 with upper bound \$8.0452, while
Decoupled and No-Verify achieve certified optima of
\$7.535 and \$6.505, respectively. All three admit W3
and W5, so the profit differences arise from capability
allocation and scheduling rather than admission.
Although Joint P1 is not certified optimal, the solver
bounds establish
\begin{equation}
    0.340\leq
    \Pi_{\rm Joint}^{\star}-\Pi_{\rm Dec}^{\star}
    \leq0.5102,
    \label{eq:capacity_coordination_bound}
\end{equation}
corresponding to a certified relative coordination benefit
of 4.51--6.77\%.
At every sampled $\beta_{\rm R}\geq1$, Joint P1 and
Decoupled attain the same certified optimum of \$9.035.
Increasing compute capacity beyond its nominal level yields
no further profit improvement at the sampled points, with
the File Ops and Other tool quotas remaining binding. Thus, the coordination loss emerges under compute
scarcity and disappears when independently selected
capabilities become compatible with globally optimal
schedules.

Together with the deadline results in
Section~\ref{subsec:baseline_comparison}, these findings
illustrate two operating regimes in which the limitation
characterized by Theorem~4 becomes economically important:
joint optimization can preserve profitable admission under
tight deadlines and improve execution economics under
compute scarcity, whereas decoupled capability selection
can be sufficient when scheduling flexibility is adequate.
Detailed results are provided in Appendix H.

\subsection{Scalability and Resource-Capacity Sensitivity}
\label{subsec:scalability}

We evaluate workloads of 5, 10, 20, 30, and 50 workflows
under original, $1.5\times$, and $2\times$ resource
capacities. Unlike Section~\ref{subsec:capacity_sensitivity},
both node capacities and aggregate tool quotas are scaled.
For the 10--50-workflow instances, common-arrival batching
uses $  A_j=0,~D_j=\lceil2L_j\rceil$, and
$T=\max_{j\in\mathcal J}D_j,$
% \begin{equation}
%     A_j=0,\qquad
%     D_j=\lceil2L_j\rceil,\qquad
%     T=\max_{j\in\mathcal J}D_j,
%     \label{eq:scalability_batching}
% \end{equation}
while preserving the underlying trace-derived tasks,
dependencies, execution profiles, qualities, costs,
revenues, and tool requirements. Detailed workload
construction is provided in Appendix I.
% Appendix~\ref{app:scalability_results}.
%
The joint MILP uses a 180-s time limit and one thread.
All heuristic and MILP solutions reported below are
independently validated.

% \begin{figure}[!t]
%     \centering
%     \subfloat[\footnotesize Original capacities]{
%         \includegraphics[width=0.47\columnwidth]{Figures/Fig_Capacity_Original.png}
%         \label{fig:capacity_profit_original}
%     }
%     \hfill
%     \subfloat[\footnotesize $1.5\times$ capacities]{
%         \includegraphics[width=0.47\columnwidth]{Figures/Fig_Capacity_1p5x.png}
%         \label{fig:capacity_profit_15}
%     }

%     \subfloat[\footnotesize $2\times$ capacities]{
%         \includegraphics[width=0.47\columnwidth]{Figures/Fig_Capacity_2x.png}
%         \label{fig:capacity_profit_20}
%     }
%     \caption{Provider profit versus workload size and resource
%     capacity. Crosses denote validated time-limit MILP
%     incumbents. The 50-workflow MILPs are not constructed
%     because of memory requirements.}
%     \label{fig:capacity_profit}
% \end{figure}

\begin{figure*}[h]
    \centering
    \subfloat[\footnotesize Original capacities]{
        \includegraphics[width=0.285\textwidth]
        {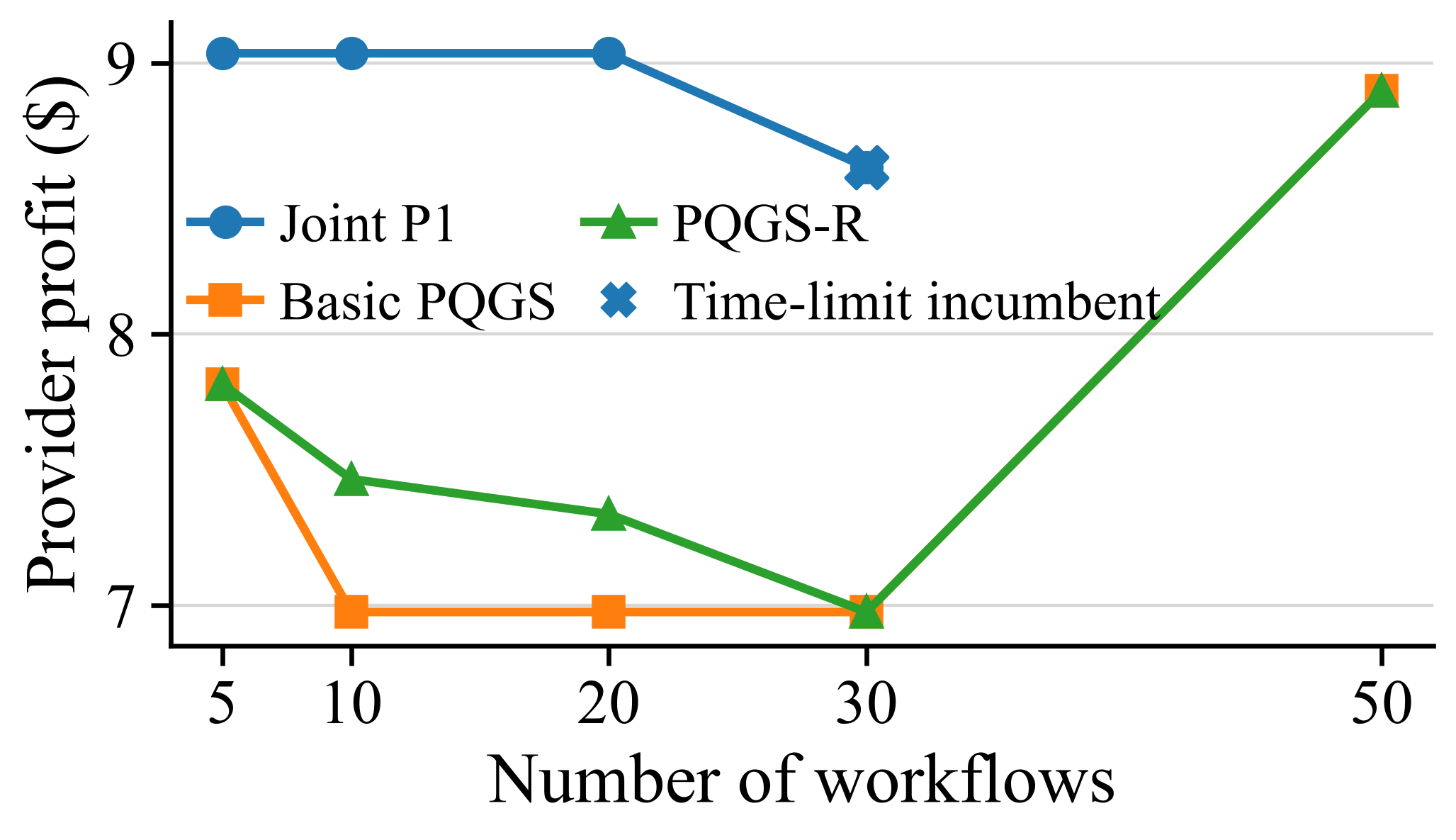}
        \label{fig:capacity_profit_original}
    }
    \hfill
    \subfloat[\footnotesize $1.5\times$ capacities]{
        \includegraphics[width=0.285\textwidth]
        {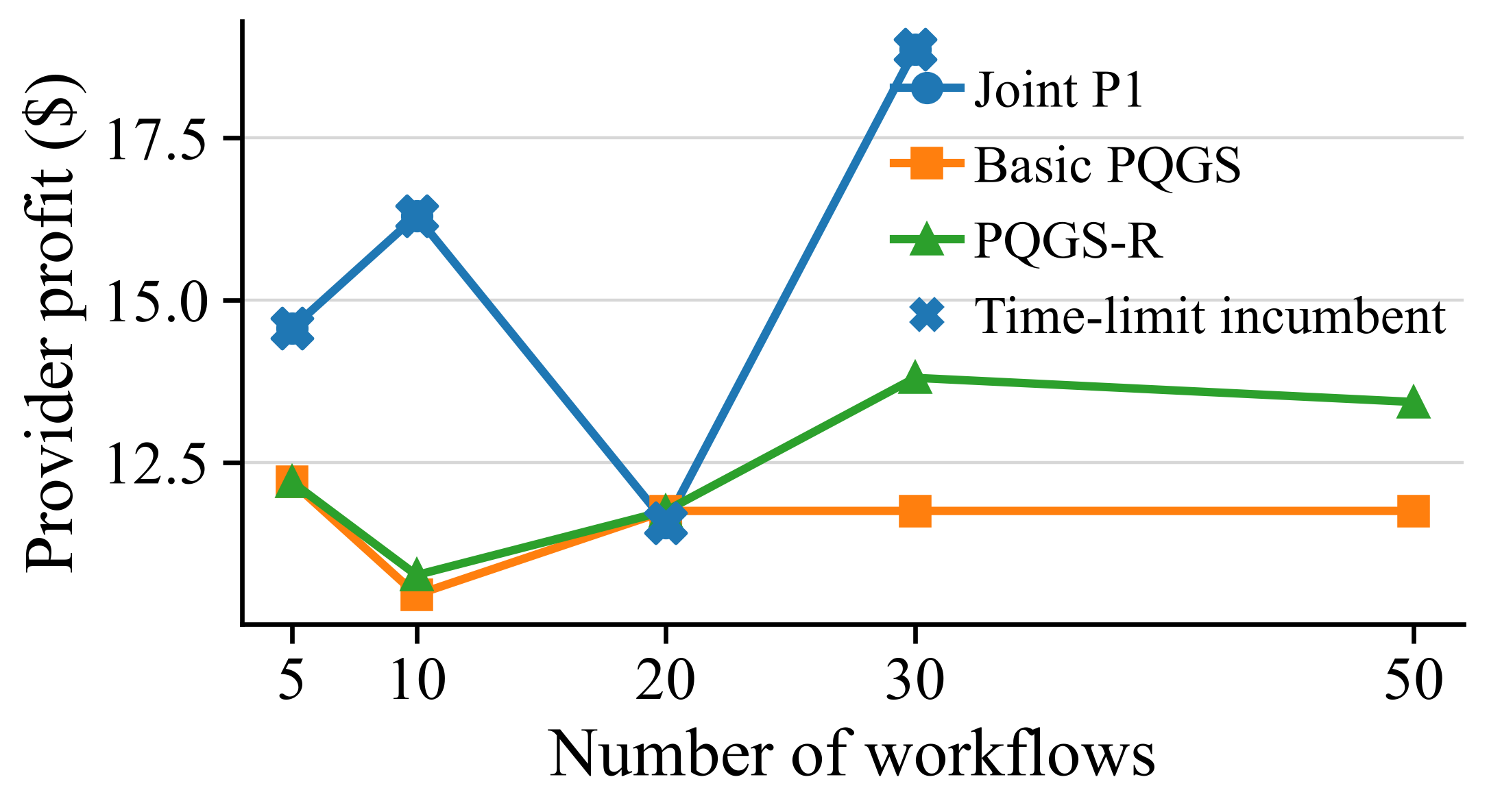}
        \label{fig:capacity_profit_15}
    }
    \hfill
    \subfloat[\footnotesize $2\times$ capacities]{
        \includegraphics[width=0.285\textwidth]
        {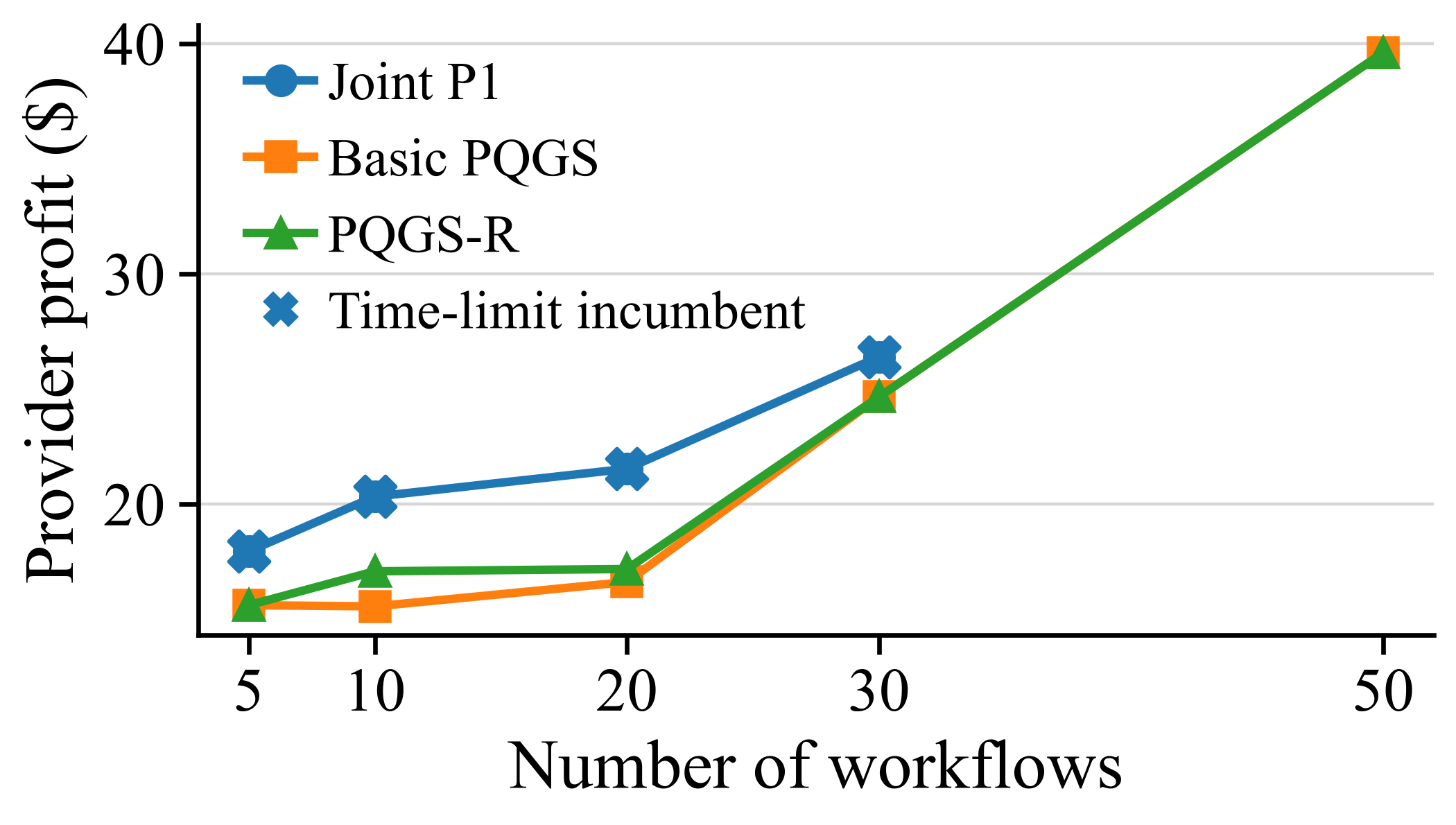}
        \label{fig:capacity_profit_20}
    }

    \caption{Provider profit versus workload size and resource
    capacity. Crosses denote validated time-limit MILP
    incumbents. The 50-workflow MILPs are not constructed
    because of memory requirements.}
    \label{fig:capacity_profit}
\end{figure*}

\begin{figure*}[h]
    \centering
    \subfloat[\footnotesize Original capacities]{
        \includegraphics[width=0.285\textwidth]
        {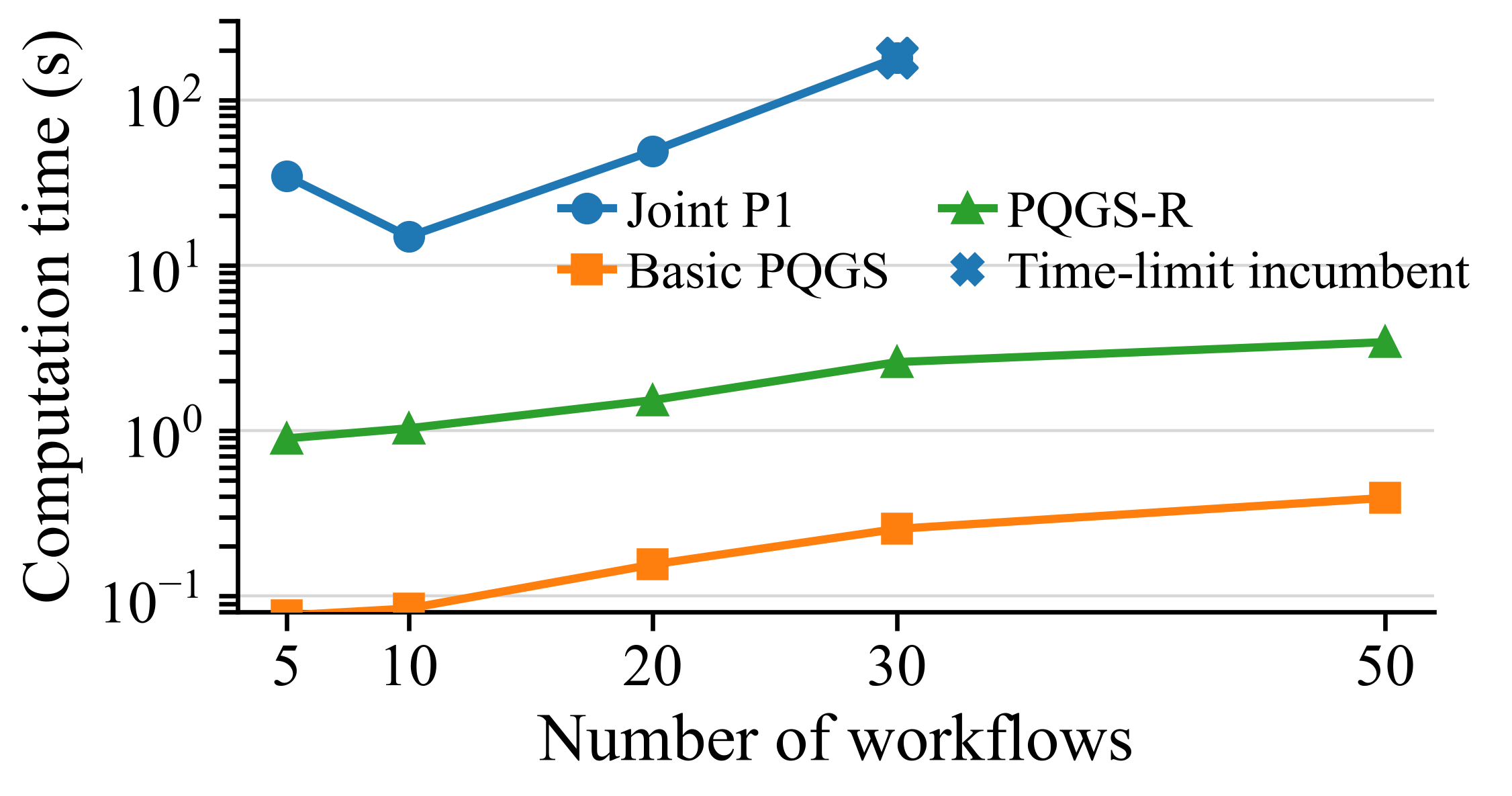}
        \label{fig:capacity_runtime_original}
    }
    \hfill
    \subfloat[\footnotesize $1.5\times$ capacities]{
        \includegraphics[width=0.285\textwidth]
        {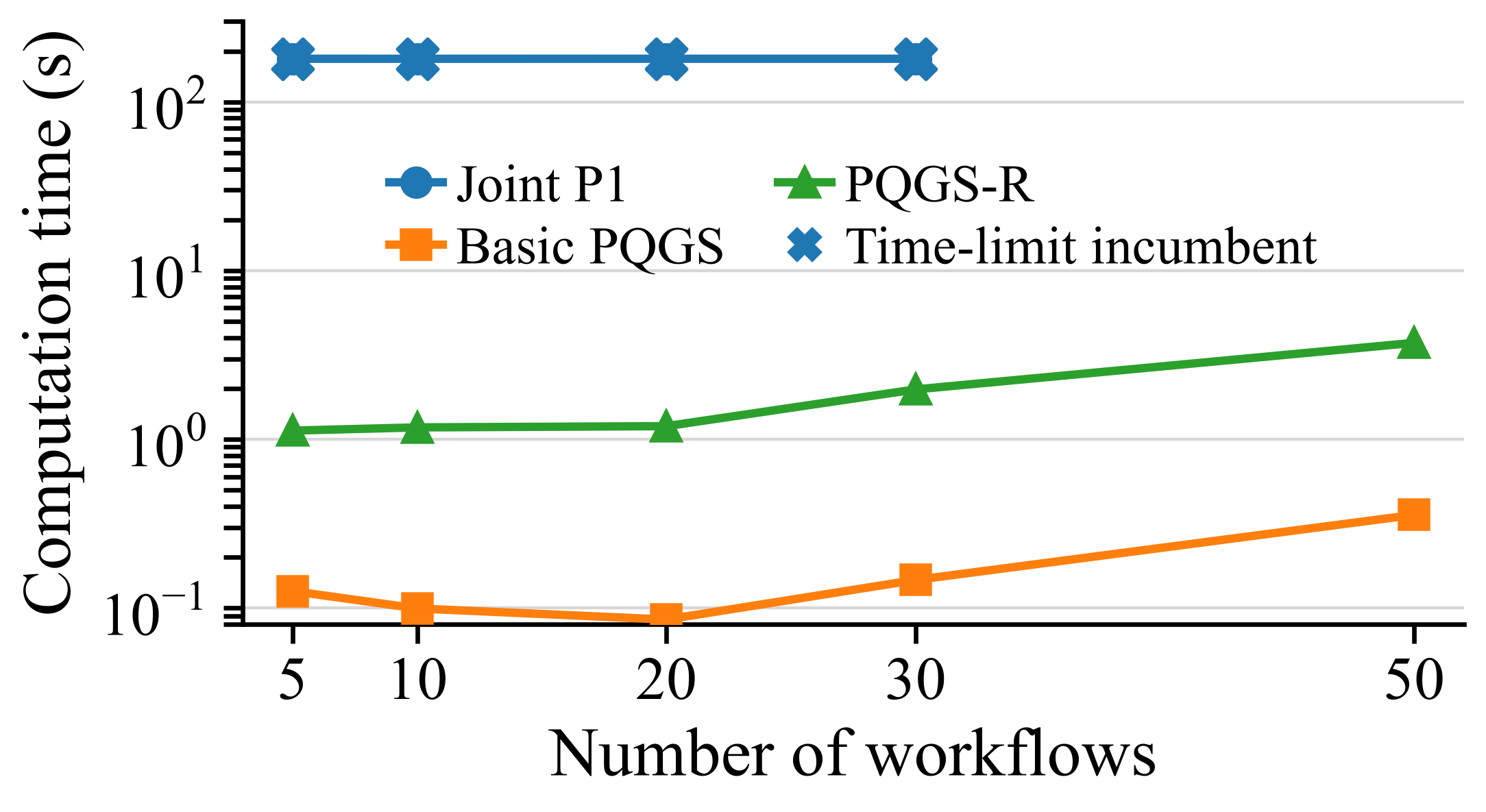}
        \label{fig:capacity_runtime_15}
    }
    \hfill
    \subfloat[\footnotesize $2\times$ capacities]{
        \includegraphics[width=0.285\textwidth]
        {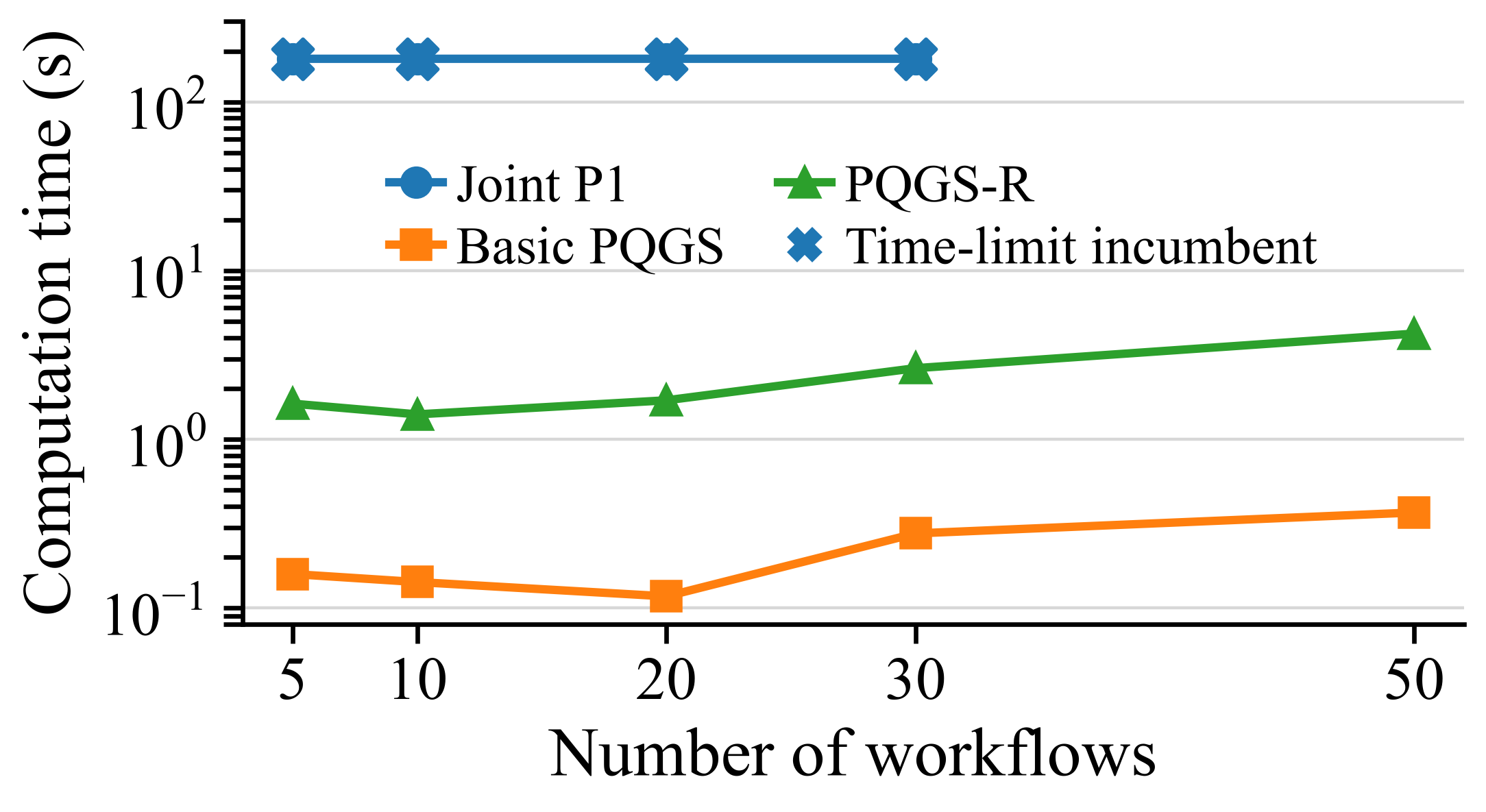}
        \label{fig:capacity_runtime_20}
    }
    \caption{Runtime versus workload size and resource
    capacity on a logarithmic scale. PQGS-R includes all
    ten serial runs; crosses denote MILP runs reaching
    the 180-s limit.}
    \label{fig:capacity_runtime}
\end{figure*}

\noindent\textbf{Provider profit and solution quality.}
Under original capacities, the MILP achieves the same
certified optimum of \$9.035 for 5, 10, and 20 workflows,
as shared-resource bottlenecks prevent additional profitable
admissions. Across these certified benchmarks, Basic PQGS
has profit shortfalls of 13.50--22.80\%, while PQGS-R
reduces this range to 13.50--18.80\%.
Additional capacity creates further profitable opportunities
and increases the value of search diversification.
The largest PQGS-R improvement occurs with 30 workflows
at $1.5\times$ capacity, where profit increases from
\$11.7495 to \$13.8020, a 17.47\% gain over Basic PQGS.
At the same capacity with 50 workflows, the gain is
14.30\%; at $2\times$ capacity, both schedulers reach
\$39.611 with 50 workflows. These results illustrate that
PQGS-R can mitigate sensitivity to early workflow-order
and placement decisions, while Proposition~1 guarantees
noninferiority to Basic PQGS.

% \begin{figure}[!t]
%     \centering
%     \subfloat[\footnotesize Original capacities]{
%         \includegraphics[width=0.47\columnwidth]{Figures/Fig_Runtime_Original.png}
%         \label{fig:capacity_runtime_original}
%     }
%     \hfill
%     \subfloat[\footnotesize $1.5\times$ capacities]{
%         \includegraphics[width=0.47\columnwidth]{Figures/Fig_Runtime_1p5x.png}
%         \label{fig:capacity_runtime_15}
%     }

%     \subfloat[\footnotesize $2\times$ capacities]{
%         \includegraphics[width=0.47\columnwidth]{Figures/Fig_Runtime_2x.png}
%         \label{fig:capacity_runtime_20}
%     }
%     \caption{Runtime versus workload size and resource
%     capacity on a logarithmic scale. PQGS-R includes all
%     ten serial runs; crosses denote MILP runs reaching
%     the 180-s limit.}
%     \label{fig:capacity_runtime}
% \end{figure}

\noindent\textbf{Computational scalability.}
Figure~\ref{fig:capacity_runtime} shows a substantial
runtime advantage over the joint MILP. For the certified
5--20-workflow benchmarks at original capacities,
Basic PQGS requires 0.0764--0.1552~s and PQGS-R
0.8976--1.5292~s, compared with 14.882--49.059~s
for the MILP.
All capacity-scaled MILPs with 5--30 workflows reach
the 180-s time limit without certification, whereas both
heuristics continue to return independently validated
feasible solutions. For the 50-workflow instances,
containing up to 535 tasks, Basic PQGS and PQGS-R
require at most 0.3920~s and 4.2287~s, respectively.
The corresponding MILPs are not constructed because
their estimated sizes exceed the practical memory budget;
hence, comparisons with time-limit incumbents do not
establish certified heuristic optimality gaps.

Overall, Basic PQGS provides low-overhead scheduling,
while PQGS-R trades additional computation for improved
profit, achieving up to 17.47\% higher profit across the
evaluated configurations. Detailed workload characteristics,
results, and solver-bound interpretations are provided in Appendix I.

\section{Conclusion}
\label{sec:conclusion}

We investigated profit-aware agent selection and verification for multi-tenant agentic AI services over heterogeneous cloud infrastructure. We formulated a MILP that jointly optimizes workflow admission, primary-agent selection, optional verification, placement, and scheduling, and developed two scalable schedulers, PQGS and PQGS-R. Numerical results show that selective verification improves provider profit by 2.83\%, 26.43\%, and 20.53\% over verification-free, mandatory-verification, and premium-only policies, respectively, while joint optimization becomes particularly valuable under tight deadlines and compute scarcity. Our analysis establishes that optimal verification usage is nonincreasing with uniform positive verifier-model charges, whereas its response to tighter quality requirements can be nonmonotonic even without admission changes or resource contention. The experiments further reveal capability substitution, verification reallocation, and workflow admission as mechanisms shaping this response. Both schedulers handle workloads of up to 50 workflows, with PQGS-R improving profit over Basic PQGS by up to 17.47\%. Overall, the results demonstrate that verification should be treated not simply as additional inference, but as a capability choice that changes workflow execution requirements and should therefore be coordinated with admission and infrastructure scheduling.

\bibliographystyle{IEEEtran}
\bibliography{References}

% %\appendix
% %\renewcommand{\thesubsectiondis}{\thesubsection}

% \input{Sections/App0}
% \input{Sections/App1}
% \input{Sections/App2}
% \input{Sections/App3}
% \input{Sections/App4}
% \input{Sections/App5}
% \input{Sections/App6}
% \input{Sections/App7}
% \input{Sections/App8}
% \input{Sections/App9}

\end{document}